\documentclass[trackchanges,twocolumn]{aastex701}
\usepackage{amsmath}
\usepackage{bm}

\newcommand{\rev}[1]{{\color{red}#1}}
\renewcommand{\rev}[1]{#1} 

\usepackage{natbib}

\begin{document}

\title{A practical approach to power-law elliptical multipole perturbations in strong gravitational lensing}

\author[0009-0005-3508-2469,gname='Leon Roman',sname=Ecker]
{Leon Roman Ecker}
\affiliation{Universit\"ats-Sternwarte M\"unchen, Fakult\"at f\"ur Physik,
Ludwig-Maximilians-Universit\"at M\"unchen,
Scheinerstr.~1, 81679 M\"unchen, Germany}
\affiliation{Max Planck Institute for Extraterrestrial Physics,
Giessenbachstr.~1, 85748 Garching, Germany}
\affiliation{Max-Planck-Institut f\"ur Astrophysik,
Karl-Schwarzschild-Str.~1, 85748 Garching, Germany}
\email[show]{ecker@usm.lmu.de}


\begin{abstract}

Galaxy-scale strong lenses are commonly approximated by elliptical mass distributions, although deviations from elliptical isodensity contours can affect the observed lensed images and the inferred lens parameters. Such deviations can arise from asymmetries in the stellar and dark matter distributions, as well as from tidal interactions with nearby galaxies. Multipole perturbations provide a way to describe this additional angular structure, but their geometry and radial dependence should also be considered. A derivation of elliptical power-law multipole perturbations expressed as truncated Fourier series is presented. Starting from the elliptical power-law multipole convergence profile, the angular structure of the perturbation is constructed using a sum of circular Fourier modes. Two formulations are considered: a standard Fourier expansion and a weighted Fourier expansion, the latter being a reparametrization of the former in which part of the information of the geometry of the underlying mass profile is factored out. The numerical accuracy of both approaches is investigated for the $m=1,3,4$ multipoles, and it is shown explicitly that the amplitudes of the Fourier terms can be constructed in a way that they are fully determined by the axis ratio $q$ and the mass density slope $\gamma$ of the underlying mass profile. Undesired singularities that arise for particular combinations of higher-order Fourier terms and profile slopes are regularized, yielding a parametrization that remains smooth across these singular configurations. The practical applicability of the method is demonstrated through an implementation in the strong-lens modeling code \textsc{PyAutoLens}, showing that the resulting representation is both computationally efficient and numerically accurate.

\end{abstract}



\section{Introduction}
\label{sec:introduction}

Early-type galaxies (ETGs) are commonly approximated by elliptical surface-brightness profiles, although their observed isophotes are in general not perfect ellipses \citep{Bender1988}. Such deviations are conventionally quantified through higher-order Fourier perturbations \citep{Lauer1985, Bender_Moellenhoff1987,Bender1989,Saglia1993,Hao2006}. In particular, the fourth-order term describes disky and boxy isophotes, while odd-order terms can describe asymmetric deviations \citep{Bender1989,Saglia1993,Rest2001}.

Angular structure beyond ellipticity is also relevant for strong gravitational lensing. Galaxy-scale lenses are commonly modeled using elliptical power-law mass distributions together with external shear, but additional angular structure can affect image positions, flux ratios, extended arcs, and time delays \citep{EvansWitt2003,CongdonKeeton2005,VanDeVyvere2022,Powell2022,Nightingale2024,ORiordan2024,Cohen2024,Stacey2024,AlZaif2026}. Such structure can originate from the lens galaxy itself or from dark matter substructures \citep{Vegetti2010,Abe2024}. Several approaches have been developed to describe deviations from smooth elliptical mass models, including pixelated potential corrections \citep{Suyu2009, Vegetti2009,Vernardos2022,Cao2025} and non-parametric or hybrid mass models \citep{Rustig2024,Biggio2023}. Multipole perturbations instead offer a compact parametrization of global angular deviations. Earlier approaches include multipole--Taylor and scale-free Fourier lens models \citep{Trotter2000,EvansWitt2001,Kawano2004,Oguri2007,KochanekDalal2004,Chu2013}. Observationally, \citet{Powell2022} found evidence for angular structure in MG~J0751+2716, while \citet{Stacey2024} inferred third- and fourth-order multipole amplitudes of approximately one percent in three galaxy-scale lenses observed with ALMA. Recent studies also emphasize on the importance of the $m=1$ multipole and explicitly use it \citep{Amvrosiadis2025,Oh2026}.

Circular multipoles with a radial dependence matched to the main deflector have been used in recent power-law lens models \citep{Powell2022,Nightingale2024,ORiordan2024,Cohen2024,Enzi2025,Lange2025}. Potential-based higher-order multipoles were also implemented in the \textsc{glafic} modelling framework \citep{Oguri2010} and used in cluster-lens models \citep{Kawamata2016,ForesToribio2022}. However, their angular structure is defined in circular coordinates and does not generally correspond to the Fourier perturbations measured relative to elliptical galaxy isophotes. To address this geometrical difference, \citet{Paugnat2025} introduced elliptical multipoles with analytic lensing solutions for $m=1,3,4$, restricted to an isothermal mass profile. 

The aim of this work is to extend elliptical multipoles to arbitrary power-law slopes enabling a self-consistent extension to frequently used power-law mass profiles. Starting from an elliptical power-law multipole convergence profile, the angular structure is represented by a truncated expansion in circular Fourier modes whose lensing potentials can be evaluated analytically. 

The paper is organized as follows. Section~\ref{sec:motivation} presents the motivation for elliptical power-law multipoles. Section~\ref{sec:circular_power_law} introduces the circular power-law multipole solution and regularization of the resonant first-order mode. Sections~\ref{sec:elliptical_powerlaw} and Appendix \ref{sec:weighted_fourier} develop the standard and weighted Fourier representations. Section~\ref{sec:truncation} shows the number of terms needed to satisfy the criterion of a given numerical accuracy, while Section~\ref{sec:sdssj0755} presents the implementation in \textsc{PyAutoLens} and apply it on SDSS J0755+3445. A summary and outlook are given in Section~\ref{sec:summary_outlook}.

\section{Lensing formalism}

\subsection{Lensing formalism}
\label{sec:lensing_formalism}

Strong gravitational lensing describes the deflection of light
from a background source by the gravitational field of a
foreground mass distribution. In the thin-lens approximation,
the three-dimensional mass distribution is projected onto
the lens plane, and the lens equation relates the angular
image position $\boldsymbol{\theta}$ to the source position
$\boldsymbol{\beta}_{\rm src}$ through

\begin{equation}
\boldsymbol{\beta}_{\rm src}
=
\boldsymbol{\theta}
-
\boldsymbol{\alpha}(\boldsymbol{\theta}),
\label{eq:lens_equation}
\end{equation}

where $\boldsymbol{\alpha}$ is the scaled deflection angle.
The deflection angle can be expressed as the gradient of
the lensing potential $\psi$,

\begin{equation}
\boldsymbol{\alpha}
=
\nabla\psi.
\label{eq:deflection_potential}
\end{equation}

The following relations are based on the standard
gravitational lensing formalism
\citep{Schneider1992,Seitz1994,BartelmannSchneider2001}.

The projected mass distribution is described through
the dimensionless convergence $\kappa$, which is defined
as the surface mass density $\Sigma$ divided by the
critical surface mass density,

\begin{equation}
\kappa(\boldsymbol{\theta})
=
\frac{\Sigma(\boldsymbol{\theta})}
{\Sigma_{\rm crit}}.
\label{eq:convergence_definition}
\end{equation}

The critical surface mass density is given by

\begin{equation}
\Sigma_{\rm crit}
=
\frac{c^2}{4\pi G}
\frac{D_{\rm s}}
{D_{\rm l}D_{\rm ls}},
\label{eq:critical_surface_density}
\end{equation}

where $D_{\rm l}$, $D_{\rm s}$, and $D_{\rm ls}$ denote
the angular diameter distances to the lens, to the
source, and between the lens and source, respectively.

The convergence and the lensing potential are related
through the two-dimensional Poisson equation,

\begin{equation}
\kappa
=
\frac{1}{2}
\nabla^2\psi.
\label{eq:poisson_motivation}
\end{equation}

The convergence therefore describes the isotropic part
of the local lensing distortion, while the shear describes
the anisotropic distortion. The two components of the
shear are related to the second derivatives of the
lensing potential through

\begin{equation}
\begin{aligned}
\gamma_1
&=
\frac{1}{2}
\left(
\frac{\partial^2\psi}{\partial x^2}
-
\frac{\partial^2\psi}{\partial y^2}
\right),
\\
\gamma_2
&=
\frac{\partial^2\psi}{\partial x\partial y},
\end{aligned}
\label{eq:shear_components}
\end{equation}

where $x$ and $y$ denote the angular coordinates in
the image plane. The shear amplitude is then
$\gamma_{\rm sh}=\sqrt{\gamma_1^2+\gamma_2^2}$.

The local mapping between the image and source planes
is described by the Jacobian matrix

\begin{equation}
\begin{aligned}
\mathcal{A}
&=
\frac{\partial\boldsymbol{\beta}_{\rm src}}
{\partial\boldsymbol{\theta}}
\\
&=
\begin{pmatrix}
1-\kappa-\gamma_1 & -\gamma_2 \\
-\gamma_2 & 1-\kappa+\gamma_1
\end{pmatrix}.
\end{aligned}
\label{eq:lensing_jacobian}
\end{equation}

The magnification is determined by the inverse
determinant of the Jacobian matrix,

\begin{equation}
\mu
=
\frac{1}{\det\mathcal{A}}
=
\frac{1}
{(1-\kappa)^2-\gamma_{\rm sh}^2}.
\label{eq:magnification}
\end{equation}

Critical
curves occur where $\det\mathcal{A}=0$, corresponding
to infinite magnification. Their positions
and shapes are therefore determined by the convergence
and shear of the lens mass distribution.

\section{Motivation}
\label{sec:motivation}

An elliptical power-law multipole should describe a deformation of the underlying surface mass distribution $\kappa$ in both its angular geometry and radial dependence. The following sections motivate these choices from isophotal measurements and strong-lensing constraints.

\subsection{Isophotal perturbations in early-type galaxies}
\label{sec:motivation_isophotes}

In isophotal analysis, deviations from a best-fitting ellipse are quantified through a Fourier expansion of the intensity along the isophote \citep{Bender_Moellenhoff1987}. Following \citet{Ciambur2015},

\begin{equation}
\begin{aligned}
I(\varphi)
&=
\left\langle I_{\rm ell}\right\rangle
+
\sum_n
\bigl[
A_n\sin(n\varphi)
+
B_n\cos(n\varphi)
\bigr]
\\
&=
\left\langle I_{\rm ell}\right\rangle
+
\sum_m
a_m
\cos\!\left[
m(\varphi-\varphi_m)
\right].
\end{aligned}
\label{eq:ciambur_isophote}
\end{equation}

where $\left\langle I_{\rm ell}\right\rangle$ is the mean intensity of the best-fitting ellipse and $\varphi$ is the eccentric anomaly. The second expression gives the equivalent amplitude--phase representation, with $a_m$ describing the strength of the deviation and $\varphi_m$ its orientation, in a form convenient for comparison with lensing multipoles.

The reference ellipse can be parametrized by $x_0(\varphi)=a\cos\varphi$ and $y_0(\varphi)=b\sin\varphi$, with semi-major and semi-minor axes $a$ and $b$ and axis ratio $q=b/a$. The eccentric anomaly follows this elliptical geometry, whereas the ordinary polar angle samples the ellipse non-uniformly \citep{Ciambur2015}. The Fourier coefficients therefore describe deformations relative to the ellipse rather than fixed radial displacements from the origin.

\subsection{From projected light to projected mass}
\label{sec:motivation_mass_light}

Isophotal perturbations are measured from stellar light, whereas strong lensing probes the projected total mass through the convergence $\kappa$. The two need not have identical angular structure, but observations suggest a close connection in massive ETGs. In the SLACS sample, \citet{Koopmans2006} found a mean difference between the position angles of light and total mass consistent with zero, together with a strong correlation between their projected ellipticities \citep{Shajib2019,Shajib2021,Stacey2024}.

The stellar component can also dominate the mass on the scales probed by strong lensing. In dynamical models of nearby massive ETGs, \citet{Mehrgan2024} found that the fitted dark-matter components contribute on average about three percent of the local mass at $r\sim1\,{\rm kpc}$. A direct lensing example is NGC~6505, discovered by Euclid at $z_{\rm lens}=0.042$ \citep{ORiordan2025}. Its Einstein radius, $\theta_{\rm E}\simeq2.5^{\prime\prime}$ or $R_{\rm E}\simeq2.1\,{\rm kpc}$, lies well within its effective radius of $R_{\rm eff}\sim12.3^{\prime\prime}$. From lensing and spectroscopic constraints, \citet{ORiordan2025} inferred a projected dark-matter fraction of $f_{\rm DM}(<R_{\rm E})=11.1^{+5.4}_{-3.5}\%$, indicating that baryons dominate the enclosed mass in their model.

Angular deviations in the stellar distribution may therefore leave an imprint on the total convergence. This does not imply identical light and mass isophotes: dark matter, mass-to-light ratio gradients, and line-of-sight structure can introduce differences. Indeed, \citet{Stacey2024} found percent-level third- and fourth-order angular structure in three strong lenses, but differing degrees of agreement between stellar and total-mass contours. A useful lensing parametrization should therefore allow the same type of geometrical deformation measured in the light, without requiring the two distributions to coincide. 

\subsection{From isophotal perturbations to lensing perturbations}
\label{sec:motivation_poisson}

Unlike a photometric isophote, a perturbation of the
lensing convergence must have a corresponding potential
$\psi$ satisfying the two-dimensional Poisson equation
given in Eq.~(\ref{eq:poisson_motivation}).

Because this equation is linear, the smooth profile
and perturbation can be treated independently. Writing
the convergence and potential as
$\kappa=\kappa_0+\kappa_{\rm pert}$ and
$\psi=\psi_0+\psi_{\rm pert}$, respectively, gives

\begin{equation}
\begin{aligned}
\nabla^2\psi_0
&=
2\kappa_0,
\\
\nabla^2\psi_{\rm pert}
&=
2\kappa_{\rm pert}.
\end{aligned}
\label{eq:poisson_decomposition}
\end{equation}

The perturbation can therefore be prescribed in the
convergence independently of the smooth mass profile.
The challenge is to construct the corresponding
lensing potential that reproduces the desired
perturbation while satisfying the Poisson equation.

\subsection{Why circular multipoles are not direct analogues of isophotal perturbations}
\label{sec:motivation_geometry}

\begin{figure*}[htbp]
    \centering
    \includegraphics[width=\textwidth]{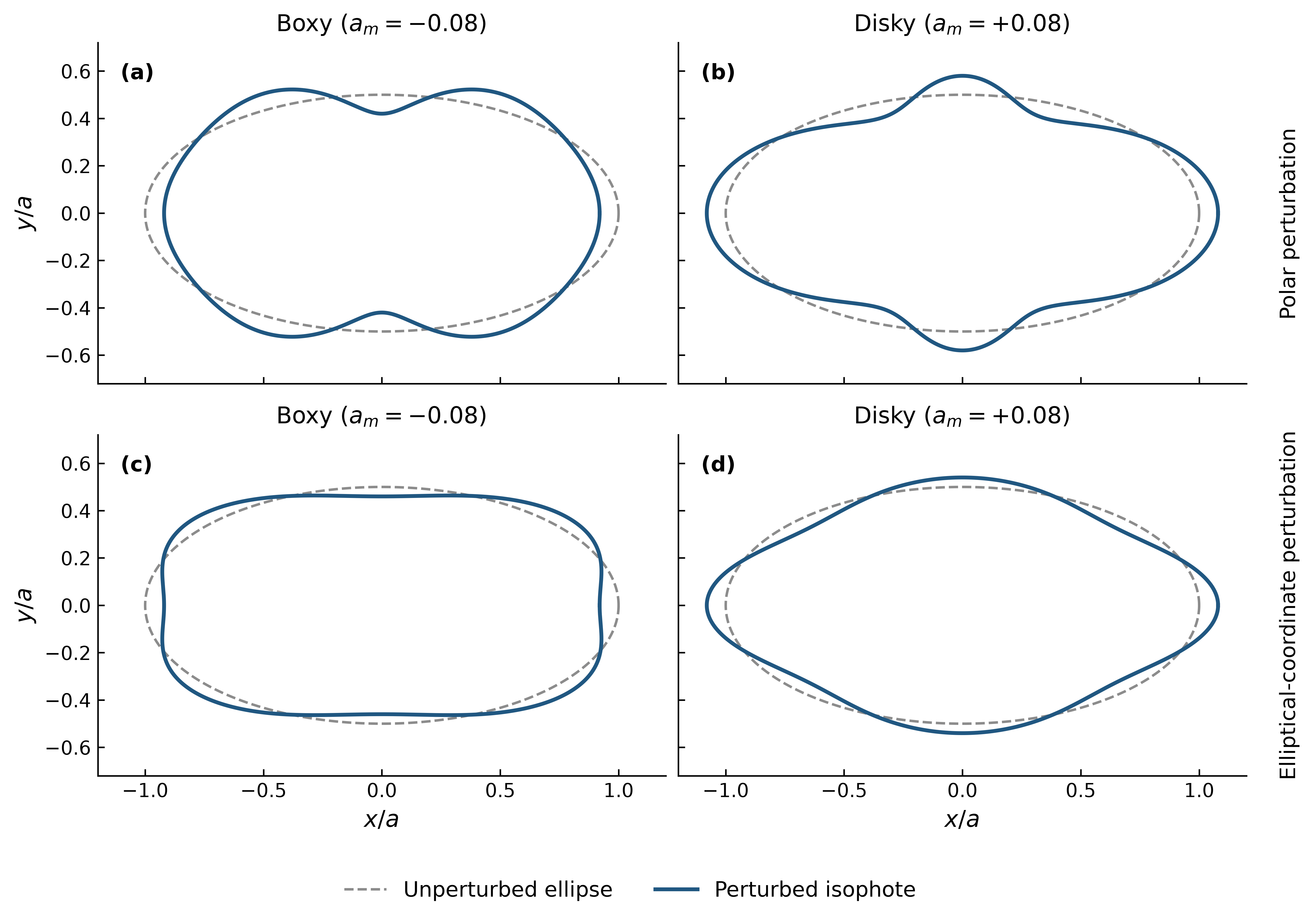}
    \caption{
    Comparison between circular-radial and ellipse-adapted fourth-order perturbations
    applied to an elliptical reference profile. The upper-left panel shows a boxy
    perturbation constructed using a circular radial multipole on an elliptical
    isophote, while the upper-right panel shows the corresponding disky perturbation.
    Because the same absolute perturbation is applied along the major and minor
    axes, the fractional perturbation is not conserved around the ellipse. The
    lower-left and lower-right panels show respectively boxy and disky perturbations
    constructed in elliptical coordinates. In this case the perturbation is defined
    relative to the elliptical reference contour, preserving the intended fractional
    deformation between the major and minor axes.
    }
    \label{fig:radial_vs_elliptical_multipole}
\end{figure*}

Circular multipoles are mathematically well defined, but their geometrical interpretation changes on an elliptical reference profile. As shown by \citet{Paugnat2025}, a circular radial perturbation applies the same absolute displacement along the major and minor axes rather than the same fractional deformation. For sufficiently elliptical lenses, this can produce distorted contours that no longer resemble the intended boxy or disky shapes. Figure~\ref{fig:radial_vs_elliptical_multipole} compares these circular-radial perturbations (upper row) with ellipse-adapted perturbations (lower row), which preserve the deformation relative to the underlying ellipse.

%

The elliptical construction of \citet{Paugnat2025} resolves this geometrical issue for isothermal profiles with $m=1,3,4$. However for non-isothermal slopes, this did not exist.

\subsection{The radial profile of the perturbation}
\label{sec:motivation_slope}

On first order, the perturbation of the same mass component should also follow the radial dependence of the main lens. Consider a smooth power-law lens whose convergence scales as $\kappa(R)\propto R^{1-\gamma}$ and an elliptical multipole perturbation with mass density slope $\gamma_m$,

\begin{equation}
\begin{aligned}
\kappa_m(R,\varphi)
=
\frac{k_m}{2}
\theta_{\rm E}^{\rev{\gamma_m}-1}
R^{1-\rev{\gamma_m}}
&\quad\times
\cos\left[
m(\varphi-\varphi_m)
\right].
\end{aligned}
\label{eq:target_elliptical_multipole}
\end{equation}

where $R$ and $\varphi$ denote coordinates adapted to the elliptical mass distribution.
We define the elliptical radius as

\begin{equation}
R^2=qx^2+\frac{y^2}{q},
\label{eq:elliptical_radius}
\end{equation}

where $q$ denotes the axis ratio. Using ordinary polar coordinates, $x=r\cos\phi$ and $y=r\sin\phi$, the elliptical radius can be written as $R=rS(\phi;q)$, where

\begin{equation}
S(\phi;q)=\sqrt{
q\cos^2\phi
+
\frac{\sin^2\phi}{q}
}.
\label{eq:S_definition}
\end{equation}

The associated eccentric angle is defined through

\begin{equation}
\varphi=\operatorname{atan2}
\left(
\sin\phi,
q\cos\phi
\right).
\label{eq:eccentric_angle}
\end{equation}

The fractional strength of the perturbation relative to the main lens is then

\begin{equation}
\frac{\kappa_m}{\kappa}
\propto
R^{\gamma-\gamma_m}.
\label{eq:relative_radial_scaling}
\end{equation}

\begin{figure*}[t]
    \centering
    \includegraphics[
        width=0.85\textwidth
    ]{
        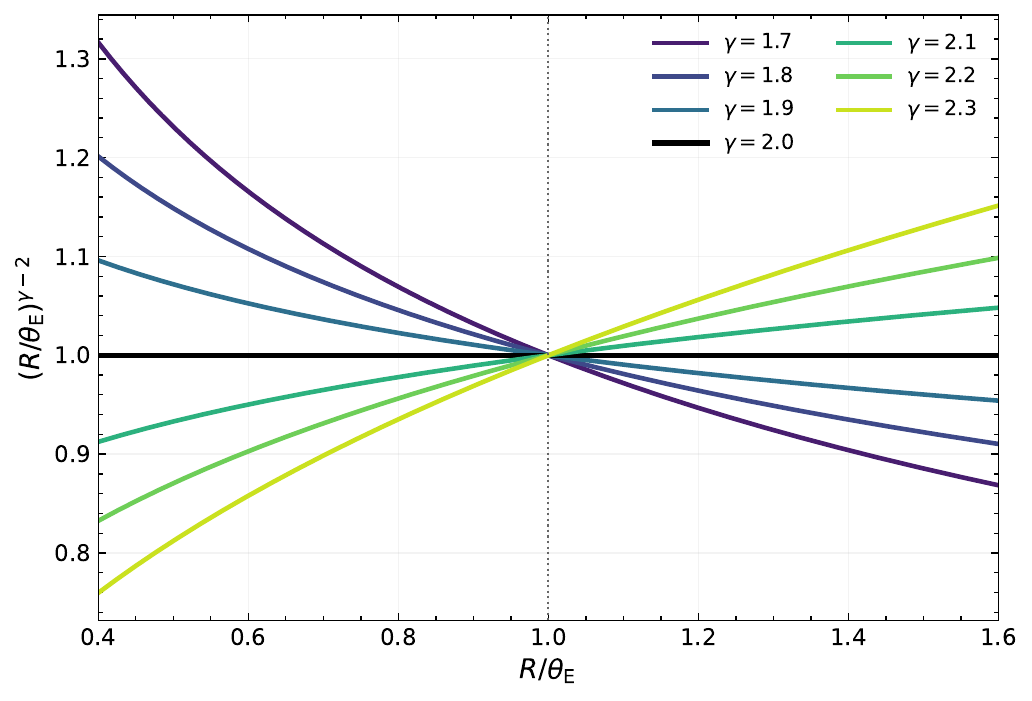
    }

    \caption{
    Radial variation of the relative strength of an isothermal multipole
    perturbation, $\rev{\gamma_m}=2$, with respect to an elliptical
    power-law (EPL) macro model with density slope $\gamma$.
    After normalization at the Einstein radius, the relative perturbation
    strength scales as
    $(R/\theta_{\rm E})^{\gamma-2}$.
    All curves therefore intersect at unity at
    $R=\theta_{\rm E}$.
    For an isothermal macro model, $\gamma=2$, the relative multipole
    strength is independent of radius.
    For shallower macro profiles, $\gamma<2$, the relative contribution of
    the isothermal multipole decreases with increasing radius, whereas for
    steeper profiles, $\gamma>2$, it increases with radius.
    }

    \label{fig:isothermal_multipole_radial_scaling}
\end{figure*}

For $\gamma_m=\gamma$, the fractional perturbation strength is independent of radius. If the slopes differ, it changes as a power law. In particular, an isothermal perturbation with $\gamma_m=2$ on a non-isothermal main lens scales as $\kappa_m/\kappa\propto R^{\gamma-2}$ which means its relative strength increases outward for $\gamma>2$ and inward for $\gamma<2$, as shown in Fig.~\ref{fig:isothermal_multipole_radial_scaling}.

Other lens models have also employed multipole prescriptions with different radial dependences \citep{Oguri2010,Kawamata2016,ForesToribio2022,MillerWilliams2025}. This can be mimicked here aswell by choosing to not match the slope of the multipole perturbation with the main mass profile.  We first focus on an ellipse-adapted angular perturbation with the same power-law slope as the main lens, $\gamma_m=\gamma_0\equiv\gamma$, and a potential satisfying $\nabla^2\psi_m=2\kappa_m$. The target convergence is given in Eq.~\ref{eq:target_elliptical_multipole}, where $R$ and $\varphi$ are adapted to the elliptical mass distribution. The remaining task is to construct a practical lensing potential that reproduces this convergence for arbitrary $\gamma$.

\section{Circular power-law multipoles}
\label{sec:circular_power_law}

We first consider the circular power-law multipole, which provides the basic solution used in the construction of the elliptical perturbation. Circular multipoles with a radial dependence matched to the underlying power-law profile have previously been used in strong-lensing analyses \citep{Powell2022,ORiordan2024,Cohen2024,Enzi2025}. Following the convention adopted by
\citet{Nightingale2024,Lange2025,Amvrosiadis2026Subhalo},
the convergence is written as

\begin{equation}
\begin{aligned}
\kappa_m^{\rm circ}(r,\phi)
&=
\frac{k_m}{2}
\theta_{\rm E}^{\gamma-1}
r^{1-\gamma}
\times
\cos\left[
m(\phi-\phi_m)
\right],
\end{aligned}
\label{eq:circular_kappa}
\end{equation}

where $r$ and $\phi$ are the usual circular polar coordinates, $k_m$ is the multipole amplitude, $\phi_m$ specifies its orientation, and $\gamma$ is the slope of the power-law profile.

A potential with a power-law ansatz can be constructed \rev{as follows, provided that $(3-\gamma)^2\neq m^2$:}
\begin{equation}
\begin{aligned}
\psi_m^{\rm circ}(r,\phi)
=
\frac{
k_m\theta_{\rm E}^{\gamma-1}
r^{3-\gamma}
}{
(3-\gamma)^2-m^2
}
\quad\times
\cos\left[
m(\phi-\phi_m)
\right].
\end{aligned}
\label{eq:circular}
\end{equation}
\rev{This is called a scale-free potential because its radial dependence is a single power law. In the following we use $\beta=3-\gamma$.}

Applying the Laplacian to Eq.~(\ref{eq:circular}) directly recovers the convergence in Eq.~(\ref{eq:circular_kappa}).

A special case occurs for the first-order multipole at the isothermal slope. For $m=1$ and $\gamma=2$, the denominator in Eq.~(\ref{eq:circular}) vanishes even though the convergence itself remains finite. This singular behavior of the usual scale-free potential was also discussed by \citet{Paugnat2025}, who showed that the isothermal $m=1$ circular multipole can be parametrized with a logarithmic potential which still satisfies the Poisson equation.

For the present application it is useful to write the solution in a form that remains smooth when $\gamma$ passes through the resonant value. Choosing the Einstein radius as the reference scale, we define the piecewise solution

\begin{equation}
\boxed{
\psi_1(r,\phi)
=
\begin{cases}
\dfrac{
\rev{k_1\theta_{\rm E}^{\gamma-1}}
}{
\beta^2-1
}
\left[
r^\beta
-
\theta_{\rm E}^{\beta-1}r
\right]
\cos(\phi-\phi_1),
&
\beta\neq1,
\\[1.2em]
\dfrac{
\rev{k_1\theta_{\rm E}}
}{
2
}
r
\ln\left(
\dfrac{r}{\theta_{\rm E}}
\right)
\cos(\phi-\phi_1),
&
\beta=1.
\end{cases}
}
\label{eq:m1_regularized_piecewise}
\end{equation}

Away from the resonance, the regularized solution differs from Eq.~(\ref{eq:circular}) only by \rev{subtracting} the \rev{homogeneous} term
\begin{equation}
\frac{
k_1\theta_{\rm E}
}{
(3-\gamma)^2-1
}
r\cos(\phi-\phi_1).
\end{equation}

Taking the laplacian of this term does not result in any additional convergence. Moreover, since $r\cos(\phi-\phi_1)$ is linear in the Cartesian image-plane coordinates, its gradient is a constant deflection. It can therefore be absorbed into a translation of the source position through the prismatic, or source-position, degeneracy \citep{Paugnat2025}. Consequently, away from the resonance the regularized and the unchanged power-law potentials are observationally equivalent, while the regularized form has the advantage of remaining smooth through $\gamma=2$.
\rev{The unregularized expression has a divergent constant-deflection contribution as $\beta\rightarrow1$. Subtracting this contribution fixes the source-position freedom, and the regularized potential and its deflection remain continuous across the resonance.}

\section{Elliptical power-law multipoles}
\label{sec:elliptical_powerlaw}

The circular solution provides the radial power-law dependence required for the more general elliptical perturbation. We therefore retain the convergence parametrization of Eq.~(\ref{eq:circular}), but replace the circular radius $r$ by the elliptical radius $R$, which follows the contours of the underlying ellipse, and the ordinary polar angle $\phi$ by the eccentric angle $\varphi$. The target convergence of the elliptical power-law multipole is given in Eq.~(\ref{eq:target_elliptical_multipole}).

\subsection{Things to consider}
\label{sec:elliptical_considerations}

For the circular power-law multipole derived in the previous section, the angular dependence of the convergence is simply $\cos[m(\phi-\phi_m)]$. This function has a particularly useful property: taking two derivatives with respect to the polar angle returns the same angular function multiplied by $-m^2$. Therefore, the circular convergence and its corresponding potential can both be written using a single angular mode and a potential can be constructed which satisfies the Poisson equation.

More generally, Fourier modes are eigenfunctions of the angular differential operator appearing in the Poisson equation. Once the radial and angular dependence of the lensing potential are separated, an angular Fourier expansion therefore allows the Poisson equation to be solved independently for each Fourier mode. This property makes the Fourier basis useful for the construction of more complicated angular perturbations\footnote{The intuitive motivation for this approach came from the YouTube channel 3Blue1Brown:\rev{~}\url{https://www.youtube.com/watch?v=r6sGWTCMz2k}}.

\begin{figure*}[htbp]
    \centering
    \includegraphics[
        width=\textwidth
    ]{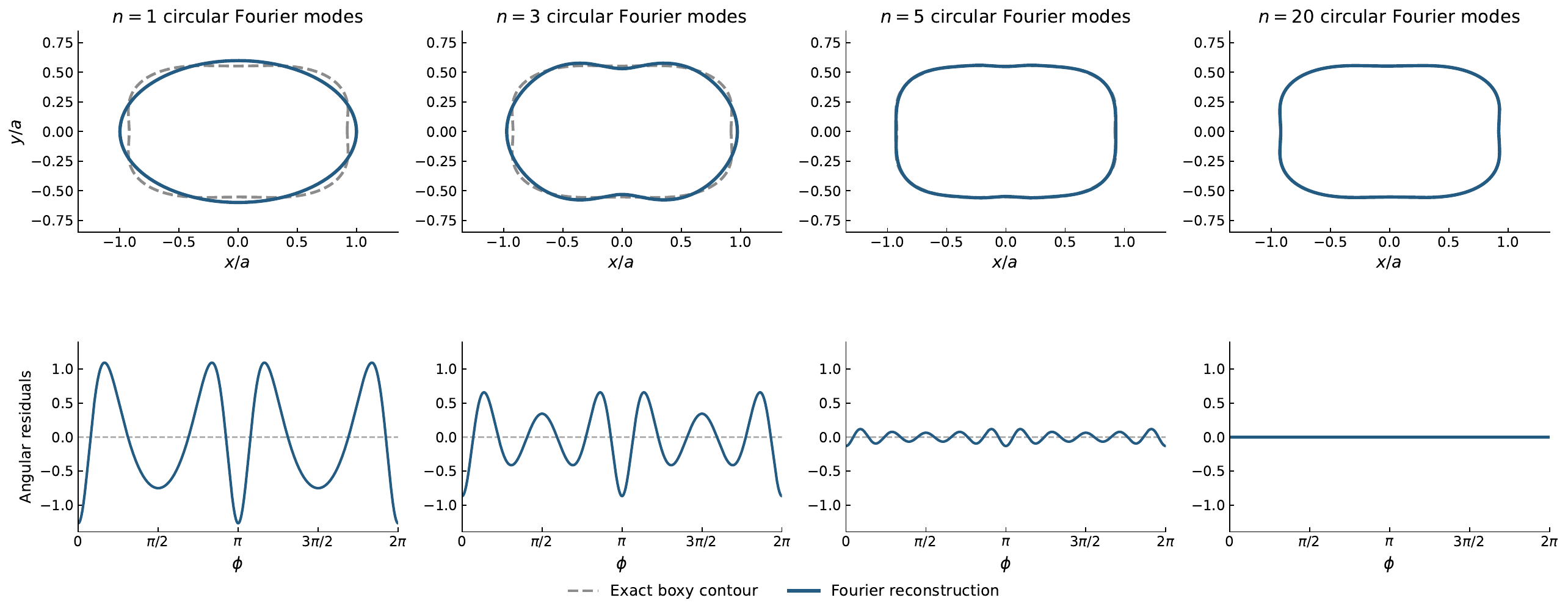}

    \caption{
    Reconstruction of an elliptical power-law $m=4$ boxy
    perturbation using an increasing number of circular
    Fourier modes for $q=0.6$, $\gamma=2$, and $\rev{a_4}=-0.08$.
    The upper panels compare the exact isodensity contour
    (grey dashed) with the reconstruction obtained from
    the truncated Fourier expansion (blue solid).
    From left to right, $n=1,3,5,20$ circular Fourier
    modes are included.
    The lower panels show the residuals between the
    exact angular structure of the perturbation and
    its Fourier reconstruction.
    \rev{The error in the final panel is not exactly zero.}
    With increasing truncation order, the reconstructed
    contours approach the exact elliptical perturbation.
    }
    \label{fig:boxy_fourier_reconstruction}
\end{figure*}

\rev{Related Fourier-based approaches have previously been used in gravitational lensing.} In particular, \citet{Schneider1991} used Fourier expansions as a practical approach to describe nearly elliptical gravitational-lens models. Fourier-series solutions for elliptical power-law mass distributions and related approaches to elliptical lens modelling were also developed by \citet{Schramm1994,Chae1998,Chae2002,EvansWitt2003}. The approach considered here follows the same basic mathematical ansatz: the more complicated angular structure of an elliptical perturbation is represented as a sum of simpler circular Fourier harmonics. By combining Fourier terms of progressively higher order, with appropriately chosen amplitudes and phases, increasingly complicated shapes can be reconstructed. With a sufficiently large number of Fourier terms, even a complicated closed contour can be traced to high accuracy. This can be seen in Fig.~\ref{fig:boxy_fourier_reconstruction}, in which the sum of a sufficiently high order of circular Fourier modes can mimic a perturbed boxy contour.

This is particularly useful because the circular Fourier terms already solve the Poisson equation, as shown for the circular power-law perturbation in Section~\ref{sec:circular_power_law}. Instead of solving the full two-dimensional Poisson equation again for the elliptical perturbation, the elliptical angular structure can therefore be decomposed into circular Fourier modes and the already known circular solution can be applied to every term independently. 
\rev{An alternative is to include part of the elliptical angular dependence directly in the potential through a weighted Fourier expansion. This representation is derived and compared with the ordinary expansion in Appendix~\ref{sec:weighted_fourier}.}

The boxy, disky, or lopsided perturbation is still defined physically by its multipole order $m$ and its amplitude $k_m$. The Fourier expansion is used only to reproduce the more complicated angular shape that results once this multipole is defined relative to an elliptical rather than a circular mass distribution.

It is therefore important to distinguish the physical multipole order $m$ from the Fourier order $n$. The quantity $m$ defines the physical perturbation, while $n$ labels the circular Fourier harmonics used to represent the angular structure of this single elliptical multipole. The amplitudes of these Fourier terms are not additional free parameters: their relative strengths are fixed by the shape and slope of the elliptical mass distribution (which will be shown in Equations \ref{eq:m1_fourier_amplitude}, \ref{eq:m3_fourier_amplitude} and \ref{eq:m4_fourier_amplitude}), while $k_m$ remains the overall perturbation amplitude. This Ansatz is illustrated in Eq.~\eqref{eq:mp_fourier_ansatz}.

\begin{equation}
    \psi_{\rm m}
    \propto
    r^\beta
    \times
    \underbrace{
        k_m
    }_{\substack{\text{perturbation strength}\\\text{of order }m}}
    \,
    \times
    \underbrace{
        \sum_{n=0}^{\infty}
        f_n \cos(n\phi)
    }_{\text{infinite circular Fourier modes}}.
    \label{eq:mp_fourier_ansatz}
\end{equation}

It may appear that the derivation of the circular power-law multipole could simply be repeated by replacing the polar coordinates $(r,\phi)$ by the elliptical coordinates $(R,\varphi)$. This is not the case. For $q\neq1$, the coordinate directions associated with $R$ and $\varphi$ are not orthogonal in the same way as the radial and angular directions of ordinary polar coordinates. Consequently, one cannot simply make the replacement $r\rightarrow R$ and $\phi\rightarrow\varphi$ in the circular solution while leaving the Poisson equation unchanged.

For this reason, the elliptical mass distribution is written in ordinary polar coordinates, while the elliptical radius $R$ and eccentric angle $\varphi$ are treated as functions of $(r,\phi)$. This preserves the polar form of the Poisson equation. The elliptical power-law multipole convergence is

\begin{equation}
\begin{aligned}
\kappa_{m,\beta}(R,\varphi)
&=
\frac{k_m}{2}
\theta_{\rm E}^{\gamma-1}
R^{\beta-2}\times
\cos\left[
m(\varphi-\varphi_m)
\right],
\end{aligned}
\label{eq:elliptical_kappa}
\end{equation}

where $\beta=3-\gamma$. For the derivations below we first consider an aligned multipole with $\varphi_m=0$. A rotation can subsequently be introduced through the multipole orientation.

\rev{With the elliptical radius defined in Eq.~\eqref{eq:S_definition},} Eq.~(\ref{eq:elliptical_kappa}) can be rewritten as

\begin{equation}
\kappa_{m,\beta}
=
\frac{k_m}{2}
\theta_{\rm E}^{\gamma-1}
r^{\beta-2}
H_{m,\beta}(\phi;q),
\label{eq:kappa_H}
\end{equation}

where all angular dependence has been collected into

\begin{equation}
H_{m,\beta}(\phi;q)
=
S(\phi;q)^{\beta-2}
\cos(m\varphi).
\label{eq:H_general}
\end{equation}

The radial dependence is therefore entirely contained
in $r^{\beta-2}$, whereas the angular dependence is
entirely contained in $H(\phi)$. This motivates the same
separation ansatz as for the circular case,

\begin{equation}
\psi(r,\phi)
=
k_m\theta_{\rm E}^{\gamma-1}
r^\beta F(\phi).
\label{eq:separation_ansatz}
\end{equation}

Related separable power-law lens potentials with arbitrary angular structure have previously been studied by \citet{WittMaoKeeton2000,Wucknitz2002}.

Substituting this ansatz into the Poisson equation
in ordinary polar coordinates gives

\begin{equation}
\begin{aligned}
\nabla^2\psi
&=
\frac{\partial^2\psi}{\partial r^2}
+
\frac{1}{r}\frac{\partial\psi}{\partial r}
+
\frac{1}{r^2}\frac{\partial^2\psi}{\partial\phi^2}
\\
&=
k_m\theta_{\rm E}^{\gamma-1}
r^{\beta-2}
\left[
\rev{F''(\phi)+\beta^2F(\phi)}
\right].
\end{aligned}
\label{eq:polar_laplacian_separation}
\end{equation}

Comparing this expression with the convergence
in Eq.~(\ref{eq:kappa_H}), the radial factors
$r^{\beta-2}$ and the common normalization cancel,
leaving the one-dimensional angular equation

\begin{equation}
F''(\phi)+\beta^2F(\phi)
=
H(\phi).
\label{eq:angular_poisson}
\end{equation}

This equation will from now on be referred to as
the angular Poisson equation.

The angular Poisson equation can be written directly in matrix form. For a physical multipole of order $m$, we denote the allowed circular Fourier orders by $n_j$ \rev{(restricted by the even or odd symmetry of the physical multipole)}, where $n_j=2j+1$ for odd $m$ and $n_j=2j$ for even $m$, with $j=0,1,2,\ldots$.
For the Fourier expansions

\begin{equation}
H_{m,\beta}(\phi;q)
=
\sum_{j=0}^{\infty}
\rev{A_{n_j}^{(m)}}
\cos(n_j\phi),
\label{eq:H_sum}
\end{equation}

and

\begin{equation}
F_{m,\beta}(\phi;q)
=
\sum_{j=0}^{\infty}
C_{m,n_j}
\cos(n_j\phi).
\label{eq:F_sum}
\end{equation}

the angular Poisson operator is diagonal in Fourier space,

\begin{equation}
\begin{pmatrix}
\beta^2-n_0^2
&
0
&
0
&
\cdots
\\
0
&
\beta^2-n_1^2
&
0
&
\cdots
\\
0
&
0
&
\beta^2-n_2^2
&
\cdots
\\
\vdots
&
\vdots
&
\vdots
&
\ddots
\end{pmatrix}
\begin{pmatrix}
C_{m,n_0}
\\
C_{m,n_1}
\\
C_{m,n_2}
\\
\vdots
\end{pmatrix}
=
\begin{pmatrix}
\rev{A_{n_0}^{(m)}}
\\
\rev{A_{n_1}^{(m)}}
\\
\rev{A_{n_2}^{(m)}}
\\
\vdots
\end{pmatrix}.
\label{eq:angular_poisson_matrix}
\end{equation}

The remaining task is therefore to represent the angular function $H(\phi)$ using functions for which this operator is easy to evaluate. For a circular Fourier mode,

\begin{equation}
\left(
\frac{d^2}{d\phi^2}
+
\beta^2
\right)
\cos(n\phi)
=
(\beta^2-n^2)
\cos(n\phi).
\label{eq:fourier_eigen}
\end{equation}

Every circular Fourier harmonic can therefore be solved independently. Substituting Eq.~\ref{eq:H_sum} and Eq.~\ref{eq:F_sum} into Eq.~\ref{eq:angular_poisson} then the angular potential away from resonance ($\beta^2 \neq n^2$) has following form

\begin{equation}
F(\phi)
=
\sum_n
\frac{\rev{A_n^{(m)}}}{\beta^2-n^2}
\cos(n\phi).
\label{eq:fourier_solution}
\end{equation}

The symmetry of the physical multipole restricts which Fourier orders can appear. For an aligned even multipole, $H(\phi+\pi)=H(\phi)$, and therefore only even Fourier harmonics are present. For an aligned odd multipole, $H(\phi+\pi)=-H(\phi)$, and therefore only odd Fourier harmonics are present. Consequently, the astrophysically relevant multipoles considered here have

\begin{align}
m=1 &: \qquad n=1,3,5,\ldots, \\
m=3 &: \qquad n=1,3,5,\ldots, \\
m=4 &: \qquad n=0,2,4,6,\ldots.
\end{align}

This symmetry has an important consequence for the resonances. The denominator in Eq.~(\ref{eq:fourier_solution}) depends on the Fourier order $n$, not on the physical multipole order $m$. Therefore, even for a physical $m=3$ perturbation, the first Fourier term has $n=1$ and becomes resonant at $\beta=1$, corresponding to an isothermal slope of $\gamma=2$. The same continuous regularization derived for the circular $m=1$ case must therefore also be applied to the $n=1$ term of the elliptical $m=3$ potential.

For later convenience, let's define \rev{the angle-dependent function}

\begin{equation}
D(\phi)
=
q^2\cos^2\phi+\sin^2\phi.
\label{eq:D_definition}
\end{equation}

Since $S^2=D/q$, while $\cos\varphi=q\cos\phi/\sqrt D$ and $\sin\varphi=\sin\phi/\sqrt D$, the angular functions for the individual multipoles can now be written explicitly.

\subsection{Elliptical $m=1$ multipole}
\label{sec:elliptical_m1}

\rev{For $m=1$, we use}

\begin{equation}
\cos\varphi
=
\frac{q\cos\phi}{\sqrt D}.
\end{equation}

By inserting this in Eq.~\ref{eq:S_definition} the angular convergence function from Eq.~\ref{eq:H_general} is written explicitly 

\begin{equation}
H_{1,\beta}
=
q^{(4-\beta)/2}
\cos\phi
D^{(\beta-3)/2}.
\label{eq:H_m1}
\end{equation}

This is no longer a pure $\cos\phi$ function as in the circular case because, for $q\neq1$, the factor $D^{(\beta-3)/2}$ also depends on \rev{the} angle. Its Fourier expansion therefore has the form
\begin{equation}
H_{1,\beta}
=\sum_{j=0}^{\infty}
A_{2j+1}^{(1)}(q,\beta)
\cos[(2j+1)\phi].
\end{equation}

Thus, one physical elliptical $m=1$ multipole generates the circular harmonics $n=1,3,5,7,\ldots$. The amplitudes $A_{2j+1}^{(1)}$ specify how strongly each of these circular Fourier modes contributes to the reconstruction of the angular function $H_{1,\beta}$.

These amplitudes are not free parameters. They are completely determined by $q$ and $\beta$ and can be obtained by projecting $H_{1,\beta}$ onto the corresponding Fourier basis function $\cos[(2j+1)\phi]$.

The odd cosine modes satisfy the orthogonality relation
\begin{equation}
\int_0^{2\pi}
\cos[(2j+1)\phi]
\cos[(2k+1)\phi]
\,d\phi
=
\pi\delta_{jk},
\end{equation}
where $\delta_{jk}$ is the Kronecker delta.

\rev{Using the orthogonality of the cosine functions,} multiplying the Fourier expansion of $H_{1,\beta}$
by $\cos[(2k+1)\phi]$ and integrating gives
\begin{equation}
\begin{aligned}
&\int_0^{2\pi}
H_{1,\beta}(\phi;q)
\cos[(2k+1)\phi]
\,d\phi
\\
&=
\sum_{j=0}^{\infty}
A_{2j+1}^{(1)}(q,\beta)
\int_0^{2\pi}
\cos[(2j+1)\phi]
\\
&\qquad\times
\cos[(2k+1)\phi]
\,d\phi
\\
&=
\sum_{j=0}^{\infty}
A_{2j+1}^{(1)}(q,\beta)
\pi\delta_{jk}
\\
&=
\pi A_{2k+1}^{(1)}(q,\beta).
\end{aligned}
\end{equation}

\rev{Thus,} the amplitude of each Fourier mode is
\begin{equation}
A_{2j+1}^{(1)}(q,\beta)
=
\frac{1}{\pi}
\int_0^{2\pi}
H_{1,\beta}(\phi;q)
\cos[(2j+1)\phi]
\,d\phi.
\end{equation}
Substituting the explicit form of $H_{1,\beta}$
then gives
\begin{equation}
\begin{aligned}
A_{2j+1}^{(1)}(q,\beta)
&=
\frac{1}{\pi}
\int_0^{2\pi}
q^{(4-\beta)/2}
\cos\phi
\\
&\quad\times
D^{(\beta-3)/2}
\cos[(2j+1)\phi]
\,d\phi.
\end{aligned}
\label{eq:m1_fourier_amplitude}
\end{equation}

Repeating this projection for all $j$ determines the complete set of Fourier amplitudes required to reconstruct the original elliptical $m=1$ perturbation.

Away from the $n=1$ resonance, the potential would be

\begin{equation}
\begin{aligned}
\psi_{1,\beta}
&=
k_1\theta_{\rm E}^{\gamma-1}
r^\beta
\\
&\quad\times
\sum_{j=0}^{\infty}
\frac{
A_{2j+1}^{(1)}
}{
\beta^2-(2j+1)^2
}
\cos[(2j+1)\phi].
\end{aligned}
\label{eq:m1_potential}
\end{equation}

Since the first term has $n=1$, the isothermal case $\gamma=2$ corresponding to $\beta=1$ \rev{is resonant}. Using the same regularization as in the circular case (Eq.~\ref{eq:m1_regularized_piecewise}), the continuous potential can instead be written as

\begin{equation}
\footnotesize
\psi_{1,\beta}^{\rm reg}
=
\begin{cases}
\begin{aligned}
&
k_1\theta_{\rm E}^{\gamma-1}
\frac{A_1^{(1)}(q,\beta)}{\beta^2-1}
\left[
r^\beta-\theta_{\rm E}^{\beta-1}r
\right]
\cos\phi
\\
&\quad
+
k_1\theta_{\rm E}^{\gamma-1}r^\beta
\sum_{j=1}^{\infty}
\frac{A_{2j+1}^{(1)}(q,\beta)}
{\beta^2-(2j+1)^2}
\cos\left[(2j+1)\phi\right],
\end{aligned}
&
\beta\neq1,
\\[1.5em]
\begin{aligned}
&
\frac{
k_1\theta_{\rm E}^{\gamma-1}A_1^{(1)}(q,1)
}{2}
r
\ln\left(
\frac{r}{\theta_{\rm E}}
\right)
\cos\phi
\\
&\quad
+
k_1\theta_{\rm E}^{\gamma-1}r
\sum_{j=1}^{\infty}
\frac{
A_{2j+1}^{(1)}(q,1)
}{
1-(2j+1)^2
}
\cos\left[(2j+1)\phi\right],
\end{aligned}
&
\beta=1.
\end{cases}
\label{eq:m1_regularized_elliptical}
\end{equation}

The first term therefore approaches the logarithmic $n=1$ solution smoothly as $\gamma\rightarrow2$, while all higher odd Fourier terms remain non-resonant.

\subsection{Elliptical $m=3$ multipole}
\label{sec:elliptical_m3}

For $m=3$, using

\begin{equation}
\cos3\varphi
=
\cos^3\varphi
-
3\cos\varphi\sin^2\varphi,
\end{equation}

one obtains

\begin{equation}
\cos3\varphi
=
\frac{
q^3\cos^3\phi
-
3q\cos\phi\sin^2\phi
}{
D^{3/2}
}.
\end{equation}

Hence,

\begin{equation}
H_{3,\beta}
=
q^{(2-\beta)/2}
\frac{
q^3\cos^3\phi
-
3q\cos\phi\sin^2\phi
}{
D^{(5-\beta)/2}
}.
\label{eq:H_m3}
\end{equation}

\rev{As for $m=1$,} this angular function again contains only odd Fourier harmonics,

\begin{equation}
H_{3,\beta}
=
\sum_{j=0}^{\infty}
A_{2j+1}^{(3)}
\cos[(2j+1)\phi].
\label{eq:m3_fourier}
\end{equation}

The amplitudes of the circular Fourier terms are

\begin{equation}
\begin{aligned}
A_{2j+1}^{(3)}(q,\beta)
&=
\frac{1}{\pi}
\int_0^{2\pi}
q^{(2-\beta)/2}
\\
&\quad\times
\frac{
q^3\cos^3\phi
-
3q\cos\phi\sin^2\phi
}{
D^{(5-\beta)/2}
}
\\
&\quad\times
\cos[(2j+1)\phi]
\,d\phi .
\end{aligned}
\label{eq:m3_fourier_amplitude}
\end{equation}

Again, these amplitudes are fully fixed by $q$ and $\beta$, while $k_3$ remains the physical amplitude of the complete elliptical $m=3$ perturbation.

An important consequence is that, since the elliptical $m=3$ perturbation is reconstructed with $n=1,3,5,\ldots$ Fourier terms, the divergent behavior at the isothermal slope also appears here. This does not occur for a circular $m=3$ perturbation at $\gamma=2$, because in the circular case the only angular mode is $n=m=3$. It appears here because the elliptical angular structure contains an $n=1$ contribution.

The $n=1$ part is therefore treated with exactly the same regularization as for the elliptical $m=1$ case,

\begin{equation} \footnotesize \psi_{3,\beta}^{\rm reg} = \begin{cases} \begin{aligned} & k_3\theta_{\rm E}^{\gamma-1} \frac{A_1^{(3)}(q,\beta)}{\beta^2-1} \left[ r^\beta-\theta_{\rm E}^{\beta-1}r \right] \cos\phi \\ &\quad + k_3\theta_{\rm E}^{\gamma-1}r^\beta \sum_{j=1}^{\infty} \frac{A_{2j+1}^{(3)}(q,\beta)} {\beta^2-(2j+1)^2} \cos\left[(2j+1)\phi\right], \end{aligned} & \beta\neq1, \\[1.5em] \begin{aligned} & \frac{ k_3\theta_{\rm E}^{\gamma-1}A_1^{(3)}(q,1) }{2} r \ln\left( \frac{r}{\theta_{\rm E}} \right) \cos\phi \\ &\quad + k_3\theta_{\rm E}^{\gamma-1}r \sum_{j=1}^{\infty} \frac{ A_{2j+1}^{(3)}(q,1) }{ 1-(2j+1)^2 } \cos\left[(2j+1)\phi\right], \end{aligned} & \beta=1. \end{cases} \label{eq:m3_regularized_elliptical} \end{equation}

The first Fourier term therefore changes continuously into the logarithmic $n=1$ solution at $\gamma=2$. 

\subsection{Elliptical $m=4$ multipole}
\label{sec:elliptical_m4}

For the even $m=4$ perturbation, the first non-zero angular mode after the monopole is $n=2$. This term becomes resonant at $\beta=2$, corresponding to $\gamma=1$. The associated homogeneous term is proportional to $r^2\cos2\phi$, which has the same radial and angular form as an external-shear contribution. Introducing such a term as part of the regularization is unwanted here because it would mix the internal multipole construction with an external-shear-like degree of freedom. We therefore do not regularize this resonance and use the scale-free $m=4$ solution only in the regime considered in this work, where $\gamma$ is sufficiently larger than 1.
\rev{The slope $\gamma=1$ is also unusual for the total mass profiles of galaxy-scale lenses and lies outside the parameter range tested here.}

For $m=4$,

\begin{equation}
\cos4\varphi
=
\frac{
q^4\cos^4\phi
-
6q^2\cos^2\phi\sin^2\phi
+
\sin^4\phi
}{
D^2
}.
\end{equation}

Therefore,

\begin{equation}
\begin{aligned}
H_{4,\beta}
&=
q^{(2-\beta)/2}
\\
&\quad\times
\frac{
q^4\cos^4\phi
-
6q^2\cos^2\phi\sin^2\phi
+
\sin^4\phi
}{
D^{(6-\beta)/2}
}.
\end{aligned}
\label{eq:H_m4}
\end{equation}

The Fourier decomposition contains only even harmonics,

\begin{equation}
H_{4,\beta}
=
A_0^{(4)}
+
\sum_{j=1}^{\infty}
A_{2j}^{(4)}
\cos(2j\phi).
\label{eq:m4_fourier}
\end{equation}

The constant Fourier amplitude is

\begin{equation}
A_0^{(4)}(q,\beta)
=
\frac{1}{2\pi}
\int_0^{2\pi}
H_{4,\beta}(\phi;q)
\,d\phi,
\label{eq:m4_A0}
\end{equation}

while for $j\geq1$ the amplitudes are

\begin{equation}
\begin{aligned}
A_{2j}^{(4)}(q,\beta)
&=
\frac{1}{\pi}
\int_0^{2\pi}
q^{(2-\beta)/2}
\\
&\quad\times
\frac{
q^4\cos^4\phi
-
6q^2\cos^2\phi\sin^2\phi
+
\sin^4\phi
}{
D^{(6-\beta)/2}
}
\\
&\quad\times
\cos(2j\phi)
\,d\phi .
\end{aligned}
\label{eq:m4_fourier_amplitude}
\end{equation}

As for the odd multipoles, the coefficients $A_{2j}^{(4)}$ are completely determined by $q$ and $\beta$, while $k_4$ remains the physical amplitude of the complete boxy or disky perturbation.

The corresponding scale-free potential is

\begin{equation} \footnotesize \begin{aligned} \psi_{4,\beta} ={}& k_4\theta_{\rm E}^{\gamma-1}r^\beta \frac{A_0^{(4)}(q,\beta)}{\beta^2} \\ &+ k_4\theta_{\rm E}^{\gamma-1}r^\beta \sum_{j=1}^{\infty} \frac{ A_{2j}^{(4)}(q,\beta) }{ \beta^2-(2j)^2 } \cos\left(2j\phi\right), \qquad \beta\neq2 . \end{aligned} \label{eq:m4_elliptical} \end{equation}

The scale-free expression in Eq.~(\ref{eq:m4_elliptical}) is used under the assumption that the relevant power-law slopes \rev{remain well above} the $\gamma=1$ resonance.

\subsection{Circular limit}
\label{sec:elliptical_circular_limit}

In the circular limit, $q\rightarrow1$, the elliptical coordinates reduce to the ordinary polar coordinates, with $R\rightarrow r$ and $\varphi\rightarrow\phi$. Therefore,

\begin{equation}
H_{m,\beta}(\phi;q)
\xrightarrow[q\rightarrow1]{}
\cos(m\phi).
\end{equation}

All Fourier coefficients then vanish except the coefficient corresponding to $n=m$. Explicitly,

\begin{align}
H_{1,\beta} &\rightarrow \cos\phi, \\
H_{3,\beta} &\rightarrow \cos3\phi, \\
H_{4,\beta} &\rightarrow \cos4\phi.
\end{align}

The elliptical construction therefore reduces continuously to the circular power-law multipole derived in Section~\ref{sec:circular_power_law}. So in the circular limit, the ansatz of Eq.~\ref{eq:mp_fourier_ansatz} is exactly the analytical solution of Sect.~\ref{sec:circular_power_law}.


\section{Choice of truncation}
\label{sec:truncation}

Since the proposed solution is expressed as infinite sums of higher-order Fourier terms, it is therefore necessary to introduce a truncation number $N$ that remains sufficiently accurate while also being computationally feasible for lens modelling.

The Fourier amplitudes can be constructed in a way that they are not additional free parameters of the lens model. For a fixed physical multipole order $m$, they can be chosen to be fully determined by the axis ratio $q$ and the power-law slope $\gamma$. It is therefore useful to quantify how many terms are required to reproduce the exact angular convergence over the relevant $(q,\gamma)$ parameter space.

For this purpose, $10^4$ points were randomly sampled over $0.3\leq q\leq0.95$ and $1.5\leq\gamma\leq2.5$. Both ranges were chosen to extend conservatively beyond the values expected for typical galaxy-scale strong lenses. Strong-lensing analyses find projected total-mass axis ratios substantially rounder than the adopted lower limit, with \citet{Barnabe2011} measuring $\langle q\rangle=0.77\pm0.04$, while the combined Euclid Q1 SLDE-A and SLDE-F lens models give a mean of approximately $\langle q\rangle\sim0.65$ \citep{Walmsley2026,Ecker2026SLDEF}. Dark-matter distributions are also expected to be rounder than the stellar component \citep{Bruderer2016}, such that $q=0.3$ represents a deliberately conservative lower bound. Similarly, strong-lensing and dynamical studies consistently find total density slopes close to the isothermal value $\gamma=2$, with typical averages around $\langle\gamma\rangle\simeq2.07$ and an intrinsic scatter of approximately $0.15$--$0.2$ \citep{Auger2010,Barnabe2011,Etherington2023,Cao2016}. The adopted interval $1.5\leq\gamma\leq2.5$ therefore also extends well beyond the range occupied by the majority of observed systems.
\rev{These bounds define the numerical experiment, rather than a restriction of the multipole construction.}

For each point, the exact angular convergence $H_{m,\beta}(\phi;q)$ was evaluated on a grid of 4096 angular positions and compared with \rev{truncated} Fourier representations \rev{$H_N(\phi;q)$, where $N$ is the number of retained terms for fixed $m$ and $\beta$.} The smallest number of terms satisfying

\begin{equation}
\epsilon_H=\max_{\phi}
\left|
H_N(\phi\rev{;q})
-H_{m,\beta}(\phi;q)
\right|
<
10^{-8}
\label{eq:criterion}
\end{equation}

was retained. Circular Fourier harmonics up to $n=120$ were allowed in the numerical search.

\begin{figure*}[t]
\centering
\includegraphics[width=\textwidth]
{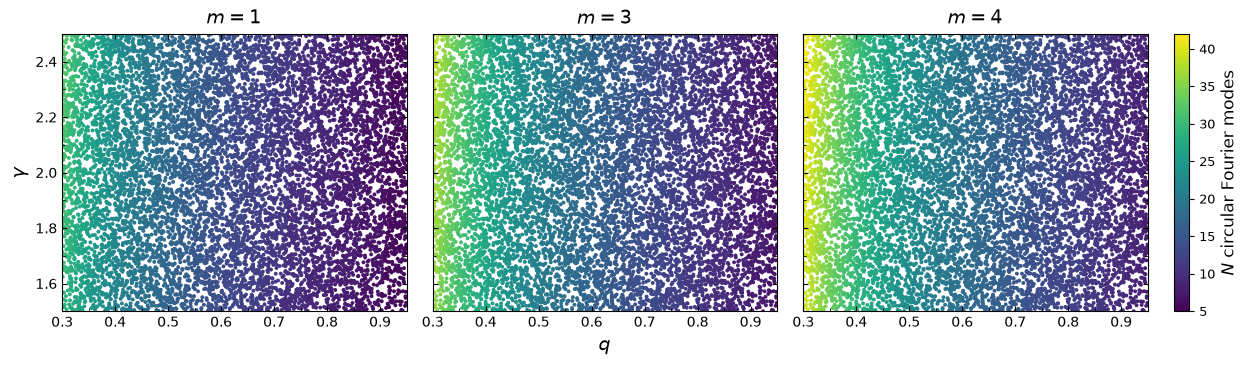}
\caption{
Number of Fourier terms required to reconstruct the exact angular
convergence with a maximum angular error
$\epsilon_H<10^{-8}$ over the sampled $(q,\gamma)$ parameter space.
The columns correspond to the physical multipole orders $m=1$, $m=3$,
and $m=4$.
}
\label{fig:fourier_truncation_comparison}
\end{figure*}

The resulting number of required terms is shown in Fig.~\ref{fig:fourier_truncation_comparison} for multipole order $m=1$, $m=3$, and $m=4$. The number of fourier terms is driven by the axis ratio $q$ and only weakly by the density slope $\gamma$. For most elliptical lenses the number of fourier terms is of order $\sim$ 20 to achieve an accuracy of atleast $10^{-8}$ according to Eq.~\ref{eq:criterion}.

\section{Application of elliptical power-law multipol\texorpdfstring{\rev{es}}{es}}
\label{sec:obs_diff}

The radial dependence of the perturbation is expected to be most relevant
for observables that compare images formed at different distances from the
lens centre. This effect is particularly important close to caustics,
where the lens mapping becomes highly sensitive to small changes in the
local potential. If the perturbation is forced to remain isothermal while
the main lens has a different mass density slope, the relative strength of
the perturbation varies with radius, as shown in
Fig.~\ref{fig:isothermal_multipole_radial_scaling}. Two images formed at different radii therefore probe different effective perturbation strengths,
which can modify the predicted magnification ratio.

\begin{figure}[t]
    \centering
    \includegraphics[width=\columnwidth]{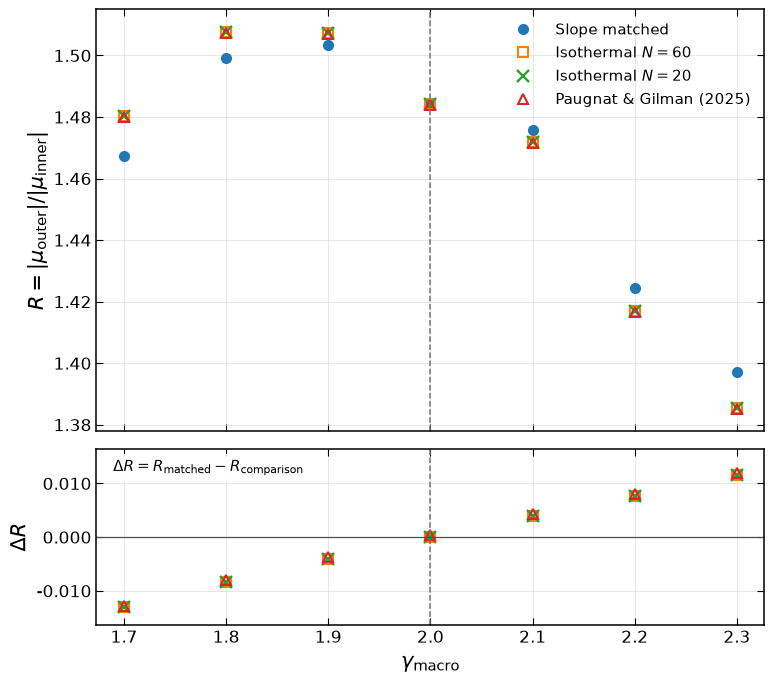}
    \caption{
    Two-image magnification ratio as a function of main mass density slope  with $\theta_{\rm E}=1$, $q=0.70$, $\phi_{\rm EPL}=0$, $m=3$, $a_3=0.02$, and $\varphi_3=0$. The plotted quantity is the ratio $R=|\mu_{\rm outer}|/|\mu_{\rm inner}|$ which is the ratio of the outer and inner image. \rev{The markers compare the slope-matched elliptical and isothermal elliptical multipole models for the different main-lens slopes $\gamma_{\rm macro}$.} The red marker
    shows the analytic isothermal solution of \citet{Paugnat2025} for
    $\gamma_{\rm macro}=2$. The differences of magnification ratios between the slope-matched and
    isothermal parametrization grows larger the bigger the discrepancy between both slopes.
    }
    \label{fig:magnification_ratio_distance}
\end{figure}

We therefore choose a fiducial model to illustrate how the two-image
magnification ratio differs for slope-matched perturbation vs. isothermal perturbations.
The quantity considered is the ratio
$R=|\mu_{\rm outer}|/|\mu_{\rm inner}|$ for the two observable images.
Figure~\ref{fig:magnification_ratio_distance} compares the slope-matched
elliptical multipole with the corresponding isothermal elliptical
multipole for several values of the macro slope
$\gamma_{\rm macro}$. For reference, the analytic isothermal solution of
\citet{Paugnat2025} is also shown for the isothermal case.
\rev{For $\gamma_{\rm macro}=2$, the slope-matched and isothermal perturbations have the same radial dependence, so the two prescriptions should agree in this limit.} 

\section{SDSS J0755+3445}
\label{sec:sdssj0755}

SDSS J0755+3445 is a galaxy-scale strong gravitational
lens from the BELLS GALLERY survey \citep{Shu2016}.
The system consists of a main deflector at
$z_{\rm l}=0.722$ and a background Lyman-$\alpha$
emitter at $z_{\rm s}=2.634$. It was observed with
the Hubble Space Telescope (HST) using WFC3/UVIS
in the F606W filter, as part of program GO-14189
(PI: Adam Bolton), with a total exposure time
of 2520\,s.

\begin{figure}[htbp]
    \centering
    \includegraphics[width=\columnwidth]
    {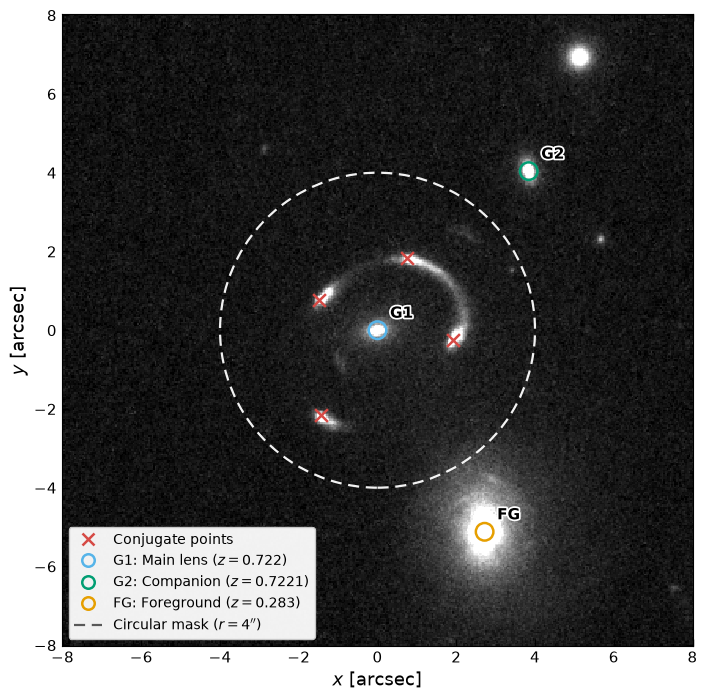}
    \caption{
    HST/WFC3 F606W image of SDSS J0755+3445.
    The main deflector G1, its companion G2,
    and the foreground galaxy FG are marked.
    The measured redshifts of G1 and FG are
    reported by \citet{Shu2016} and
    \citet{Barone2024}, respectively.
    The redshift of G2 is not spectroscopically
    confirmed, and it is modelled in the same
    lens plane as G1. \rev{Red crosses indicate the adopted image positions used as conjugate-point constraints, while the dashed white circle marks the $4''$ circular mask. Pixels outside this circle are masked.}
    }
    \label{fig:J0755_image}
\end{figure}

Figure~\ref{fig:J0755_image} shows the HST image
together with the adopted conjugate image positions
and the circular fitting mask. In addition to
the main deflector G1, the field contains a
companion galaxy G2 and a foreground galaxy
at $z=0.283$ \citep{Barone2024}.

The system has been investigated in several
previous studies. \citet{Ritondale2019a}
performed a detailed lens and source
reconstruction, while \citet{Ritondale2019b}
investigated possible perturbations associated
with dark matter substructure. The system was
also included in the automated lens modelling
analysis of \citet{Etherington2022} and the
mass-density profile study of
\citet{Etherington2023}.

More recently, \citet{Barone2024} found that
including circular multipole perturbations
improved the reconstruction compared with an
elliptical power-law model with external shear.
We therefore use this system to apply the
elliptical multipole formalism developed
in this work.

\subsection{Mass model}
\label{sec:j0755-mass-profile}

The main deflector is described by an elliptical
power-law (EPL) mass distribution
\citep{KassiolaKovner1993,Kormann1994,Barkana1998,TessoreMetcalf2015,ORiordan2020},
with convergence

\begin{equation}
\kappa_{\rm EPL}(\xi)
=
\frac{3-\gamma}{1+q}
\left(
\frac{\theta_{\rm E}}{\xi}
\right)^{\gamma-1},
\qquad
\xi^2=x^2+\frac{y^2}{q^2}.
\label{eq:j0755-epl}
\end{equation}

Here, $q$ is the minor-to-major axis ratio and
$\gamma$ is the density slope.
The parameter $\theta_{\rm E}$ denotes the
Einstein-radius normalization used by
\textsc{PyAutoLens}, rather than the
area-equivalent Einstein radius calculated
from the tangential critical curve of the
full lens system.

We extend the EPL using the elliptical power-law
multipoles of orders $m=1,3,4$ derived in
Section~\ref{sec:elliptical_powerlaw}.\footnote{
The implementation in \textsc{PyAutoGalaxy} is
available at
\url{https://github.com/PyAutoLabs/PyAutoGalaxy/blob/main/autogalaxy/profiles/mass/total/power_law_multipole_elliptical.py}.
}
Following Eq.~\eqref{eq:kappa_H}, their
convergence contributions are

\begin{equation}
\begin{aligned}
\delta\kappa_{1,\beta}(r,\phi)
&=
\frac{k_1}{2}
\theta_{\rm E}^{\gamma-1}
r^{\beta-2}H_{1,\beta}(\phi;q),
\\
\delta\kappa_{3,\beta}(r,\phi)
&=
\frac{k_3}{2}
\theta_{\rm E}^{\gamma-1}
r^{\beta-2}H_{3,\beta}(\phi;q),
\\
\delta\kappa_{4,\beta}(r,\phi)
&=
\frac{k_4}{2}
\theta_{\rm E}^{\gamma-1}
r^{\beta-2}H_{4,\beta}(\phi;q),
\end{aligned}
\label{eq:j0755-multipoles}
\end{equation}

where $\beta=3-\gamma$. The corresponding
angular functions are given in
Eqs.~\eqref{eq:H_m1}, \eqref{eq:H_m3},
and \eqref{eq:H_m4}. The complete convergence of the main
deflector is therefore

\begin{equation}
\kappa_{\rm main}
=
\kappa_{\rm EPL}
+
\delta\kappa_{1,\beta}
+
\delta\kappa_{3,\beta}
+
\delta\kappa_{4,\beta}.
\label{eq:j0755-total-multipoles}
\end{equation}

The multipoles share the centre, Einstein-radius
normalization $\theta_{\rm E}$, density slope
$\gamma$, axis ratio and position angle of
the EPL.

We do not include an independent $m=2$ perturbation,
since the quadrupolar structure is mainly captured by the ellipticity of the EPL. Since we additionally add external
shear (which also adds quadrupolar angular freedom), we did not see the necessity to add a third quadrupolar angular freedom in the form of $m=2$ multipoles. In \citet{Etherington2024Shear} it is discussed that external shear can also absorb deviations from the
assumed internal mass distribution rather than
representing a purely external tidal field.

\subsection{Modelling strategy}
\label{sec:j0755-models}

We model the HST/F606W imaging using
\textsc{PyAutoLens}
\citep{NightingaleDye2015,Nightingale2018,Nightingale2021},
with a circular mask of radius $4''$.
Both the EPL and EPL+elliptical-multipole models
include external shear, parameterized by
its two components $(\gamma_1,\gamma_2)$.

The companion galaxy G2 is represented by
a singular isothermal sphere (SIS, which is technically a EPL with $\gamma=2$ and $q=1$) in the
same lens plane as G1, while the foreground
galaxy is represented by a separate SIS.
Their centres are fixed to the measured
light positions, with free mass normalizations.
Multi-plane ray tracing accounts for the
foreground deflection.

Throughout the analysis, we adopt the
spatially flat \texttt{Planck15}
$\Lambda$CDM cosmology \citep{Planck2016},
with $H_0=67.74\,\mathrm{km\,s^{-1}\,Mpc^{-1}}$
and $\Omega_{\rm m,0}=0.3075$.

The surface brightness of galaxies can be accurately
represented by a multi-Gaussian expansion (MGE)
\citep{Cappellari2002}. More recently,
\citet{He2024} demonstrated the flexibility and
effectiveness of MGEs for modelling the lens light
in strong gravitational lensing. This approach
has since been adopted in several strong-lens
modelling studies
\citep{Walmsley2026,Ecker2026Winny,
Ecker2026SLDEF,Nightingale2026ECLIPSE}. We represent the lens light using two groups of
30 Gaussians, with widths fixed on a logarithmic
grid. All components share a common centre,
while the Gaussians within each group share
an ellipticity. Their intensities are determined linearly with a non-negativity constraint.

A parametric S\'ersic source initializes
the modelling, followed by a pixelized
source reconstruction on an adaptive
Delaunay mesh with natural-neighbour
interpolation and \texttt{AdaptSplitPower}
regularization.

We use the Source, Light and Mass (SLaM)
pipeline \citep{Etherington2022,He2022Subhalo,He2024}
to initialize and refine the source,
lens light and mass distribution before
fitting the final models. Both models
use the same preparation, source
adaptation, lens-light geometry and
positional constraints.

The four conjugate positions (taken from \citealt{Barone2024})
constrain the corresponding rays to
converge in the source plane. Models
exceeding a source-plane separation
threshold of $0.3''$ receive a
positions-likelihood penalty. 

We adopt broad initial priors on the EPL
parameters and external shear. For each
elliptical multipole, independent
zero-mean Gaussian priors are applied
to the two angular components, with
standard deviations of $0.10$ for
$m=1$ and $0.03$ for $m=3,4$.
The SLaM pipeline transfers the fitted
parameter distributions between stages,
while source regularization remains
free in the final mass-model searches. The nonlinear parameter searches
are performed using the nested sampler
\textsc{nautilus} \citep{Lange2023Nautilus}.

Including external shear and both SIS
perturbers, the EPL and
EPL+elliptical-multipole models contain
10 and 16 free nonlinear mass parameters,
respectively, excluding lens-light and
source-reconstruction parameters.

\subsection{Model diagnostics}
\label{sec:j0755-diagnostics}

\begin{figure*}[htbp]
    \centering
    \includegraphics[width=\textwidth]
    {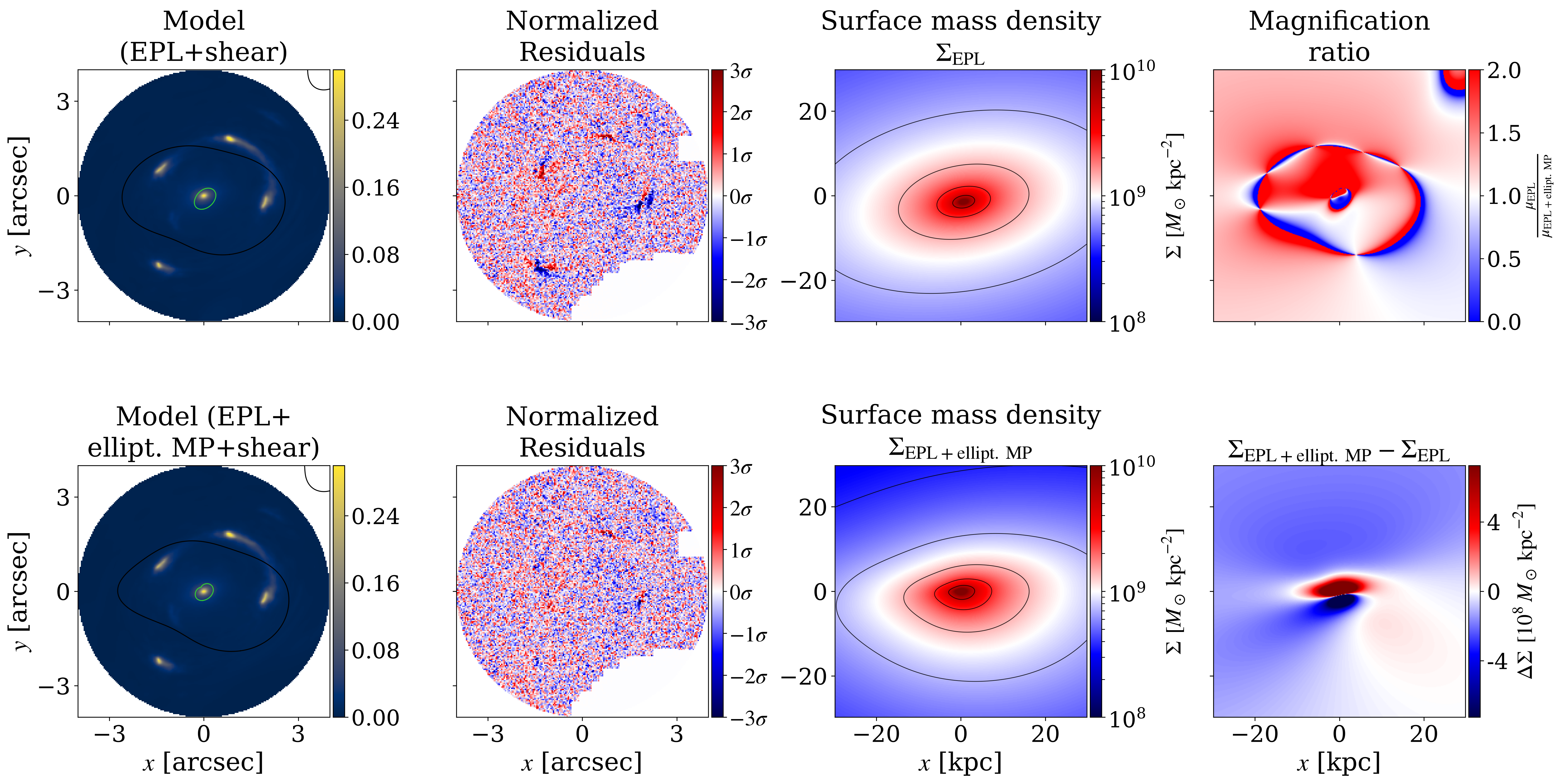}
    \caption{
    Lens-model diagnostics for SDSS J0755+3445.
    The upper and lower rows show the EPL+shear
    and EPL+\rev{slope-matched }elliptical-multipole+shear models,
    respectively. Both models include the
    companion galaxy G2 and the foreground galaxy FG as seen in Fig.~\ref{fig:J0755_image}. The first three columns show the
    model image with critical curves (tangential critical curve in black and radial critical curve in green), the normalized residuals,
    and the surface mass density of the main
    deflector. The upper-right panel shows the signed magnification ratio
    $\mu_{\rm EPL}/\mu_{\rm EPL+ellipt.\,MP}$.
    The lower-right panel shows the
    surface-density difference defined
    in Eq.~\eqref{eq:j0755-density-difference}.
    \rev{The two panels in the last column therefore show different quantities: a full-system magnification ratio and a difference of main-deflector surface densities.}
    \rev{The surface mass density maps show only the main deflector, whereas G2 and FG are included in the full-lens critical curves and magnification.}
    }
    \label{fig:j0755-model-diagnostics}
\end{figure*}

Figure~\ref{fig:j0755-model-diagnostics}
compares the reconstructions obtained
with the EPL+shear and
EPL+\rev{slope-matched }elliptical-multipole+shear models.
The surface mass density of the main
deflector is calculated using the
convergence definition in
Eq.~\eqref{eq:convergence_definition}
and the critical surface mass density
in Eq.~\eqref{eq:critical_surface_density}.

The surface mass density maps show only the main
deflector, whereas G2 and the foreground
galaxy remain included in the calculation
of the full-system critical curves
and magnification, following the
Jacobian and magnification relations
in Eqs.~\eqref{eq:lensing_jacobian}
and \eqref{eq:magnification}.

The surface-density difference is defined as

\begin{equation}
\Delta\Sigma
=
\Sigma_{\mathrm{EPL+ellipt.\,MP}}
-
\Sigma_{\mathrm{EPL}},
\label{eq:j0755-density-difference}
\end{equation}

where both terms represent the complete
main-deflector density in their respective
fitted models. The difference therefore
includes changes in the EPL parameters
as well as the multipole contribution.

This application demonstrates the elliptical
multipole parametrization in an observed
system already known to require additional
angular structure.

\subsection{\texorpdfstring{\rev{Model comparison and uncertainties}}{Model comparison and uncertainties}}

\label{sec:j0755-model-comparison}

\rev{The maximum-likelihood EPL+shear model leaves visible residuals in this system. Adding the slope-matched elliptical multipoles reduces these residuals, and the changes in the tangential critical curves are clearly visible in Fig.~\ref{fig:j0755-model-diagnostics}. The critical curves are calculated using the full lens system, including G2 and FG.}

\rev{The EPL+shear and EPL+slope-matched elliptical-multipole+shear models have 10 and 16 free nonlinear mass parameters, respectively. A smaller residual is therefore not sufficient on its own to establish a statistical preference for the more complex model. We present the maximum-likelihood reconstructions to demonstrate the application of the new parametrization, without claiming a model-selection result from these images alone.}

\rev{Reliable parameter uncertainties are more difficult to obtain for a complex system such as SDSS J0755+3445. This is not unique to the multipole model: \citet{Etherington2022} introduced a likelihood cap for the same object to account for source-discretization noise and found that it substantially changed the inferred uncertainties. We therefore do not report parameter uncertainties from the maximum-likelihood solutions shown here.}

\section{Summary and outlook}
\label{sec:summary_outlook}

This work presents a general construction of elliptical power-law multipole perturbations for strong gravitational lensing. The motivation is to retain the physical interpretation of multipoles as deviations from an underlying elliptical mass distribution while allowing the radial profile of the perturbation to follow the power-law slope of the main lens. Defining the perturbation in elliptical coordinates preserves its relation to the underlying isodensity contours, while matching the power-law slopes prevents an artificial radial trend in the fractional perturbation strength. 

Starting from the circular case, the perturbation of an elliptical power-law model was constructed. Since each order $m$ of the multipole parametrization in this work is parametrized with circular Fourier modes, the singular case ($n=1, \gamma=2$) for odd multipoles is regularised. 
The elliptical perturbation was then reduced to an angular Poisson equation and can be solved using two representations. In the ordinary Fourier representation, the elliptical angular structure is decomposed into circular Fourier harmonics. In Sect.~\ref{sec:weighted_fourier}, an alternative weighted Fourier representation is presented, which incorporates part of the known elliptical geometry directly into the potential and therefore reduces the amount of angular structure that has to be reconstructed by the remaining circular Fourier modes. The amplitudes of the Fourier terms of both parametrizations are completely determined by $q$, $\gamma$, and the physical multipole order $m$.

Although both representations are exact in the infinite-series limit, practical lens modelling requires the series to be truncated. The required number of terms remains computationally manageable over a deliberately broad range of axis ratios and density slopes relevant for galaxy-scale strong lenses as seen in Fig.~\ref{fig:weighted_truncation_comparison}. For the $m=1$ mode, the ordinary Fourier construction provides the more efficient and numerically robust description and allows the resonant $n=1$ contribution to be treated explicitly. For the higher-order $m=3$ and $m=4$ perturbations considered here, the weighted representation generally reaches the required accuracy with fewer retained terms. A practical implementation can therefore use the ordinary Fourier representation for $m=1$ and the weighted representation for $m=3$ and $m=4$.

The slope matched elliptical multipole perturbation formalism was also applied to SDSS J0755+3445. The EPL+elliptical-multipole+shear model leaves fewer residuals than the EPL+shear model, and the effect of the perturbations can clearly be seen in the different critical-curve shapes in Fig.~\ref{fig:j0755-model-diagnostics}.

\citet{MillerWilliams2025} instead adopted
multipole potentials proportional to $r^2$,
motivated by observations that deviations from elliptical isophotes can remain constant or
increase towards larger radii
\citep{Chaware2014}. The potential parametrization used \rev{there} follows \citet{Kawamata2016} and the earlier \textsc{glafic} framework of \citet{Oguri2010}. They further argued that the shorter relaxation times in the inner regions of galaxies may lead to stronger residual perturbations at larger radii following mergers or tidal interactions. A potential proportional to $R^2$ can also be achieved with the elliptical perturbation presented in this work but it can even be generalised by not matching the slope of the main EPL to the perturbation itself. This will create one additional free parameter and should be tested in future work.

Higher-order multipoles can affect the inferred Hubble
constant $H_0$ at the level of a few percent
\citep{VanDeVyvere2022,AlZaif2026}.
It would therefore be useful to investigate their
impact on time-delay cosmography using the slope-matched
elliptical multipoles presented here.
Technically the framework here also allows the multipole slope $\gamma_m$
to differ from the slope $\gamma$ of the main lens,
which could provide a better description of the mass
distributions of some galaxies, although this would
introduce an additional free parameter.

In classical isophotal analyses, the strength of boxy, disky, or lopsided structure can vary between isophotes. A single scale-free multipole cannot reproduce this full radial freedom. A Multi-Gaussian Expansion (MGE) parametrization of the convergence provides a possible alternative for introducing substantially greater flexibility. The surface density can be represented by a sum of Gaussian components. Different Gaussian components dominate at different radii, so the shape of the total isodensity contours can change with radius which even allows isodensity twists (the surface mass equivalent of isophote twists).

An additional advantage of an MGE description is that the same mathematical framework can be used for the observed surface brightness of the lens galaxy. MGE models have long been used to represent galaxy surface-brightness distributions \citep{Cappellari2002}, and their application to strong-lens modelling has recently been demonstrated by \citet{He2024}. This potentially allows the light and mass distributions
to be described within a common framework, for example
through a constant mass-to-light ratio or a radially
varying $M/L$ relation, as already done in combination
with dark matter haloes by
\citet{Li2026Jackpot,Li2026Quasar}. The main disadvantage in the present context is interpretability: the strength of a particular angular perturbation is no longer represented by a single parameter such as $k_m$. An MGE may therefore provide greater flexibility for reconstructing complicated mass distributions, while the multipole parametrization remains better suited to directly measuring and comparing specific modes of angular structure. \rev{The} surface brightness profile of galaxies can change over different wavelength observations \citep{Vika2013}, which makes the MGE treatment biased. \rev{At} higher redshifts, the angular size decreases, which makes this approach also suszeptible to the resolution of the data.

A useful next step is therefore to apply the elliptical power-law multipoles developed here to further realistic and observed strong lenses and compare them both with existing circular multipole prescriptions and with more flexible descriptions such as MGE mass models. Such a comparison would quantify the trade-off between flexibility and physical interpretability and determine whether the additional structural freedom of an MGE is required by the data or whether a small number of physically interpretable multipole amplitudes already provides a sufficient description of the angular complexity of galaxy-scale lenses.

Current and future wide-field space surveys are increasing the number of known strong
gravitational lenses. Based on Euclid DR1, more than
$10^5$ high-confidence lens candidates are expected
over the full survey \citep{EuclidLines2026DR1,
EuclidHolloway2026DR1,Lines2025NatureEuclid},
consistent with earlier forecasts \citep{Collett2015}.
Roman commissioning observations have already yielded
hundreds of lens candidates \citep{Lines2026Roman},
with forecasts for both Roman and the China Space
Station Telescope (CSST) predicting a similar number of strong lenses of order $10^5$
\citep{Wedig2025Roman,Cao2024CSST}.
The high spatial resolution of space-based imaging
enables studies of both higher-order angular complexity
and dark matter substructure, with one in every 70
Euclid lenses predicted to yield a subhalo detection
\citep{ORiordan2023}.  Given the degeneracy between higher-order angular
structure in the projected mass distribution and
perturbations induced by dark matter substructure \citep{Vegetti2024,ORiordan2024,Cohen2024},
the mass profile introduced in this work could identify a large samples of
lenses exhibiting angular complexity, whose physical
origin could subsequently be investigated through
more detailed modelling.

\section*{Acknowledgments}
I want to thank my mentor Stella Seitz, who encouraged me two years ago not to be afraid of working through the mathematics behind the lensing quantities of the simpler circular power-law profiles and investigating this form of perturbation. More than that, she taught me that truly understanding a problem is already an important part of solving it. Her encouragement and way of thinking have stayed with me throughout this work. She will be dearly missed.\\
I also want to thank Marco Lombardi, who, without realizing it, helped set this paper in motion when he asked me for the circular power-law perturbation equations to implement in his lensing code. With the ambition to send him something more general than the specific solution he had asked for led me to explore the broader problem, and that ambition ultimately grew into this paper.
\\
I thank 3blue1brown for providing me the idea for the ordinary Fourier ansatz.
I thank James Nightingale for implementing these equations into PyAutoLens. 
I thank Giacomo Queirolo, Carla Schmitt, Sherry Suyu, Ralf Bender, Roberto Saglia and Maximilian Fabricius for helpful comments and discussions on earlier versions of this manuscript.
\\
Artificial-intelligence-assisted tools were used during parts of the preparation of this work, including language editing, code development and debugging, and the exploration of alternative mathematical formulations. In particular, the weighted Fourier ansatz introduced in this work originated from an AI-assisted exploration of possible representations of the angular solution. The resulting formulation was subsequently developed, checked, and validated by the author against the defining lensing equations and numerical calculations. All scientific interpretations, methodological choices, and conclusions presented in this work are the responsibility of the author.

\newpage
\bibliography{sample701}{}
\bibliographystyle{aasjournalv7}

\appendix

\section{Critical curves, magnification, and caustics}
\label{app:critical_curves}

Since the angular potential function $F(\phi)$ has been constructed explicitly, the magnification, critical curves, and caustics can also be obtained directly from the same representation. We write the potential in the general scale-free form

\begin{equation}
\psi(r,\phi)
=
Cr^\beta F(\phi),
\end{equation}

with

\begin{equation}
C
=
a_m\theta_{\rm E}^{\gamma-1}.
\end{equation}

The lensing Jacobian can be written as

\begin{equation}
\bm A
=
\bm I
-
\bm\nabla\bm\nabla\psi.
\end{equation}

Defining

\begin{equation}
u(r)
=
Cr^{\beta-2},
\end{equation}

the Jacobian in the orthonormal polar basis becomes

\begin{equation}
\bm A
=
\begin{pmatrix}
1-u\beta(\beta-1)F
&
-u(\beta-1)F'
\\
-u(\beta-1)F'
&
1-u(\beta F+F'')
\end{pmatrix},
\end{equation}

where primes denote derivatives with respect to $\phi$.

The magnification is

\begin{equation}
\mu
=
\frac{1}{\det\bm A}.
\end{equation}

Therefore,

\begin{equation}
\begin{aligned}
\mu^{-1}(r,\phi)
={}&
\left[
1-u\beta(\beta-1)F
\right]
\left[
1-u(\beta F+F'')
\right]
\\
-
u^2(\beta-1)^2(F')^2.
\end{aligned}
\label{eq:magnification_scale_free}
\end{equation}

Using again the angular Poisson equation,

\begin{equation}
F''+\beta^2F=H,
\end{equation}

the inverse magnification can be written more compactly as

\begin{equation}
\mu^{-1}
=
1-uH(\phi)+u^2\rev{\mathcal{D}_{\rm crit}(\phi)},
\end{equation}

where

\begin{equation}
\begin{aligned}
\rev{\mathcal{D}_{\rm crit}(\phi)}
={}&
\beta(\beta-1)F
\left(
\beta F+F''
\right)
\\
&-
(\beta-1)^2(F')^2.
\end{aligned}
\label{eq:D_critical}
\end{equation}
\rev{This coefficient is different from the elliptical-geometry function $D(\phi)$ defined in Eq.~\eqref{eq:D_definition}.}

Critical curves are defined by positions where

\begin{equation}
\det\bm A=0.
\end{equation}

For the scale-free potential considered here, this condition becomes

\begin{equation}
1-uH(\phi)+u^2\rev{\mathcal{D}_{\rm crit}(\phi)}=0.
\end{equation}

For every angular position $\phi$, this is a quadratic equation in $u$. For $\rev{\mathcal{D}_{\rm crit}(\phi)}\neq0$, the two formal solutions are

\begin{equation}
u_\pm(\phi)
=
\frac{
H(\phi)
\pm
\sqrt{
H(\phi)^2-4\rev{\mathcal{D}_{\rm crit}(\phi)}
}
}{
2\rev{\mathcal{D}_{\rm crit}(\phi)}
}.
\label{eq:u_critical}
\end{equation}

Since

\begin{equation}
u
=
Cr^{\beta-2},
\end{equation}

the radial position of the corresponding critical curve is

\begin{equation}
r_{{\rm crit},\pm}(\phi)
=
\left[
\frac{
u_\pm(\phi)
}{
C
}
\right]^{1/(\beta-2)}.
\label{eq:r_critical}
\end{equation}

Only solutions that produce a real and positive value of $r_{\rm crit}$ correspond to physical critical curves. The two branches can be identified through the eigenvalues of the lensing Jacobian. Once the critical curve has been determined, the corresponding caustic follows by mapping it into the source plane using the lens equation. In the orthonormal polar basis, the deflection field is

\begin{equation}
\bm\alpha
=
Cr^{\beta-1}
\left[
\beta F\,\bm e_r
+
F',\bm e_\phi
\right].
\end{equation}

The corresponding caustic can therefore be written parametrically as

\begin{equation}
\begin{aligned}
\bm\beta_{\rm caustic}(\phi)
={}
r_{\rm crit}(\phi)\bm e_r
\\
-
C
r_{\rm crit}(\phi)^{\beta-1}
\left[
\beta F(\phi)\bm e_r
+
F'(\phi)\bm e_\phi
\right].
\end{aligned}
\label{eq:caustic_parametric}
\end{equation}

Varying $\phi$ over $[0,2\pi)$ traces the caustic in the source plane.

For the ordinary Fourier representation, $F$, $F'$, and $F''$ are finite trigonometric sums after truncation. Writing

\begin{equation}
F_N(\phi)
=
\sum_n
f_n\cos(n\phi),
\end{equation}

the derivatives follow analytically as

\begin{align}
F_N'(\phi)
&=
-\sum_n
n f_n\sin(n\phi),
\\
F_N''(\phi)
&\rev{=}
-\sum_n
n^2 f_n\cos(n\phi).
\end{align}

\begin{figure*}[t]
    \centering
    \includegraphics[width=\textwidth]{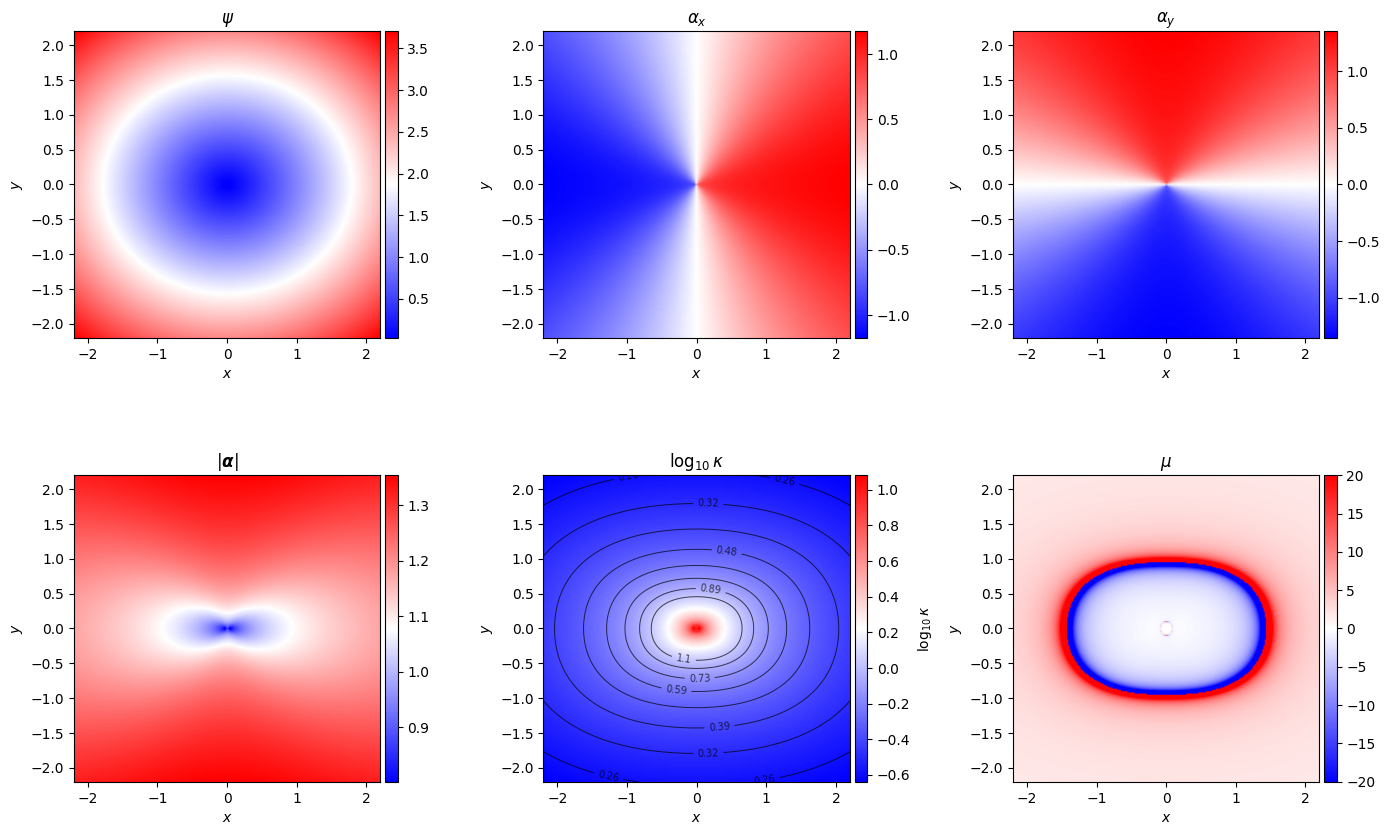}
    \caption{
    Lensing quantities of a fiducial power-law+power-law multipole perturbation with $\theta_E=1.2$, $\gamma=1.9$ and $q=0.7$. The position angle of the perturbation is aligned with the major axis of the underlying elliptical power-law profile which is aligned with the x-axis.
    From left to right, the upper row shows the lensing potential $\psi$, the
    two Cartesian components of the deflection angle $\alpha_x$ and $\alpha_y$,
    and the lower row shows the deflection magnitude
    $|\boldsymbol{\alpha}|$, the  convergence
    $\log_{10}\kappa$, and the magnification $\mu$.
    The black contours in the convergence panel correspond to values of the
    linear convergence $\kappa$, while the underlying colour scale shows
    $\log_{10}\kappa$. The magnification is clipped to
    $-20\leq\mu\leq20$ for visualization. The formally singular central pixel
    is interpolated from neighbouring pixels for display purposes only and is
    not modified in any numerical calculation.
    }
    \label{fig:potential_deflection_kappa}
\end{figure*}

The critical curves, magnification, and caustics can therefore be evaluated without numerical differentiation and analytically. The simple radial solution for the critical curves relies on all terms sharing the same scale-free radial dependence. Additional lens components with a different radial dependence, such as an external shear or another mass profile, generally break this simple formulation. In that case, the magnification remains analytically calculable from the Hessian of the total lensing potential. The deflection angle, potential, convergence and magnification for a fiducial elliptical power-law+power-law \rev{perturbation} \rev{is shown} in Fig.~\ref{fig:potential_deflection_kappa}.

\newpage

\section{Generalization to arbitrary multipole orders}
\label{sec:appendix_arbitrary_multipoles}

The elliptical power-law multipole construction is not
restricted to $m=1,3,4$, but can be generalized to
arbitrary integer multipole orders $m$. Starting from
the angular convergence function defined in
Eq.~(\ref{eq:H_general}), the angular dependence
can be expressed through \rev{the complex representation of the eccentric angle.}

\rev{We can then write}
\begin{equation}
\cos(m\varphi)
=
\frac{
\operatorname{Re}\left[(q\cos\phi+i\sin\phi)^m\right]
}{
D(\phi)^{m/2}
}.
\end{equation}

Applying the binomial theorem gives
\begin{equation}
\begin{aligned}
(q\cos\phi+i\sin\phi)^m
&=
\sum_{\ell=0}^{m}
\binom{m}{\ell}
q^{m-\ell}\cos^{m-\ell}\phi\,
i^\ell\sin^\ell\phi.
\end{aligned}
\end{equation}

Only even powers of $i$ contribute to the real part.
Setting $\ell=2k$ and using $i^{2k}=(-1)^k$,
we obtain
\begin{equation}
\begin{aligned}
\operatorname{Re}\left[(q\cos\phi+i\sin\phi)^m\right]
=
\sum_{\substack{k\geq0\\2k\leq m}}
(-1)^k
\binom{m}{2k}
q^{m-2k}
\cos^{m-2k}\phi
\sin^{2k}\phi.
\end{aligned}
\end{equation}

Using $H_{m,\beta}=S^{\beta-2}\cos(m\varphi)$
and $S^2=D/q$, the general angular convergence
function becomes
\begin{equation}
\begin{aligned}
H_{m,\beta}(\phi;q)
&=
q^{(2-\beta)/2}
D(\phi)^{(\beta-m-2)/2}
\quad\times
\sum_{\substack{k\geq0\\2k\leq m}}
(-1)^k
\binom{m}{2k}
q^{m-2k}
\cos^{m-2k}\phi
\sin^{2k}\phi.
\end{aligned}
\label{eq:H_arbitrary_m}
\end{equation}

The sum contains only even powers of $\sin\phi$
and terminates at the largest integer $k$ for
which $2k\leq m$. The symmetry of the angular convergence function
restricts the allowed circular Fourier orders.
Odd multipoles contain only odd Fourier harmonics,
while even multipoles contain only even harmonics.
Truncating the Fourier expansion at an arbitrary
order $N$ gives

\begin{equation}
H_{m,\beta}^{(N)}(\phi;q)
=
\begin{cases}
\displaystyle
\sum_{j=0}^{N}
\rev{A_{2j+1}^{(m)}}\cos[(2j+1)\phi],
& m\ \mathrm{odd},
\\[1.2em]
\displaystyle
\rev{A_{0}^{(m)}}
+
\sum_{j=1}^{N}
\rev{A_{2j}^{(m)}}\cos(2j\phi),
& m\ \mathrm{even}.
\end{cases}
\label{eq:arbitrary_m_fourier}
\end{equation}

The corresponding Fourier amplitudes are obtained
using the orthogonality of the cosine functions,

\begin{equation}
\rev{A_{n}^{(m)}}(q,\beta)
=
\frac{1}{\pi}
\int_0^{2\pi}
H_{m,\beta}(\phi;q)
\cos(n\phi)\,d\phi,
\qquad n\geq1.
\label{eq:arbitrary_m_fourier_amplitude}
\end{equation}

For even multipoles, the constant Fourier term
has the normalization

\begin{equation}
\rev{A_{0}^{(m)}}(q,\beta)
=
\frac{1}{2\pi}
\int_0^{2\pi}
H_{m,\beta}(\phi;q)\,d\phi.
\label{eq:arbitrary_m_fourier_A0}
\end{equation}

For odd multipoles, the first Fourier term has
$n=1$ and becomes resonant at $\beta=1$,
corresponding to $\gamma=2$. Using the same
regularization as in
Eq.~(\ref{eq:m1_regularized_piecewise}),
the potential for arbitrary odd multipole orders
can be written as

\begin{equation}
\psi_m^{(N)}(r,\phi)
=
\begin{cases}
\begin{aligned}
&
k_m\theta_{\rm E}^{\gamma-1}
\frac{\rev{A_{1}^{(m)}}(q,\beta)}{\beta^2-1}
\left[
r^\beta-\theta_{\rm E}^{\beta-1}r
\right]\cos\phi
\\
&\quad+
k_m\theta_{\rm E}^{\gamma-1}r^\beta
\sum_{j=1}^{N}
\frac{\rev{A_{2j+1}^{(m)}}(q,\beta)}
{\beta^2-(2j+1)^2}
\cos[(2j+1)\phi],
\end{aligned}
& \beta\neq1,
\\[2em]
\begin{aligned}
&
\frac{k_m\theta_{\rm E} \rev{A_{1}^{(m)}}(q,1)}{2}
r\ln\left(\frac{r}{\theta_{\rm E}}\right)\cos\phi
\\
&\quad+
k_m\theta_{\rm E}r
\sum_{j=1}^{N}
\frac{\rev{A_{2j+1}^{(m)}}(q,1)}
{1-(2j+1)^2}
\cos[(2j+1)\phi],
\end{aligned}
& \beta=1.
\end{cases}
\label{eq:arbitrary_m_odd_potential}
\end{equation}

For even multipole orders, the expansion contains
the constant Fourier term and higher even
harmonics. The corresponding potential
is

\begin{equation}
\begin{aligned}
\psi_m^{(N)}(r,\phi)
=
k_m\theta_{\rm E}^{\gamma-1}r^\beta
\Bigg[
\frac{\rev{A_{0}^{(m)}}(q,\beta)}{\beta^2}
\quad+
\sum_{j=1}^{N}
\frac{\rev{A_{2j}^{(m)}}(q,\beta)}
{\beta^2-(2j)^2}
\cos(2j\phi)
\Bigg].
\end{aligned}
\label{eq:arbitrary_m_even_potential}
\end{equation}

For even multipoles, the $n=2$ Fourier term
becomes resonant at $\gamma=1$ and is not
regularized in this work. The expressions
above are therefore used away from the
remaining resonances.

The construction can thus be extended to
arbitrary multipole orders without introducing
additional free Fourier amplitudes. In this
work, the numerical accuracy is investigated
explicitly only for $m=1,3,4$.

\section{Weighted Fourier representation}
\label{sec:weighted_fourier}

As \rev{introduced in Section~\ref{sec:elliptical_powerlaw}}, an alternative
to the ordinary circular Fourier representation is to
incorporate part of the known elliptical geometry
directly into the potential. We briefly derive this
weighted Fourier representation and compare its
numerical convergence with the ordinary approach.

\subsection{Elliptical weight and potential ansatz}

Using the ellipticity parameter

\begin{equation}
\epsilon=\frac{1-q^2}{1+q^2},
\end{equation}

the angular function $D(\phi)$ can be written as

\begin{equation}
D(\phi)=
\frac{1+q^2}{2}
\left(1-\epsilon\cos2\phi\right).
\end{equation}

We therefore define the elliptical weight

\begin{equation}
s(\phi)=1-\epsilon\cos2\phi.
\label{eq:weighted_fourier_s}
\end{equation}

The angular convergence function for an aligned
elliptical multipole of order $m$ can be expressed as

\begin{equation}
H_{m,\beta}(\phi;q)
=
\begin{cases}
K_m P_{m/2}(\cos2\phi)s(\phi)^{\nu_m},
& m\ \mathrm{even},
\\[0.8em]
K_m\cos\phi\,
P_{(m-1)/2}(\cos2\phi)s(\phi)^{\nu_m},
& m\ \mathrm{odd},
\end{cases}
\end{equation}

where $K_m$ contains the angle-independent factors,
$P_j$ is a polynomial of degree $j$, and

\begin{equation}
\nu_m=\frac{\beta-m-2}{2}.
\end{equation}

\rev{More explicitly, with $t=\cos2\phi$ and $j=m/2$ for even $m$ or $j=(m-1)/2$ for odd $m$, the normalization and polynomial are}
\begin{equation}
\rev{K_m(q,\beta)=q^{(2-\beta)/2}\left(\frac{1+q^2}{2}\right)^{\nu_m},}
\end{equation}
\begin{equation}
\rev{P_j(t;q,m)=\frac{1}{2^j}\sum_{k=0}^{j}(-1)^k\binom{m}{2k}q^{m-2k}(1+t)^{j-k}(1-t)^k.}
\end{equation}
\rev{The polynomial is fixed by the multipole order and axis ratio and is not an additional free function.}

The angular convergence therefore contains a known
factor $s^{\nu_m}$ associated with the elliptical
geometry. Rather than reconstructing this dependence
entirely through circular Fourier modes, we include
part of it directly in the potential through
\begin{equation}
F_m(\phi)
=
\underbrace{
s(\phi)^{\lambda_m}
}_{\text{elliptical weight}}
\;
\underbrace{
Q_m(\phi)
}_{\text{remaining angular structure}}.
\label{eq:weighted_fourier_ansatz}
\end{equation}

The function $s(\phi)^{\lambda_m}$ contains the known
angular dependence associated with the ellipse and
is chosen to be a power law to satisfy the angular
Poisson equation (since $H\propto s^\nu$,
$\lambda_m=\nu+2$).
The remaining function $Q_m(\phi)$ is represented
by circular Fourier modes,

\begin{equation}
Q_m(\phi)
=
\begin{cases}
\displaystyle
\sum_{j=0}^{\infty} c_j\cos(2j\phi),
& m \text{ even}, \\[10pt]
\displaystyle
\cos\phi\sum_{j=0}^{\infty} c_j\cos(2j\phi),
& m \text{ odd}.
\end{cases}
\end{equation}

The additional factor $\cos\phi$ for odd multipoles
ensures that the expansion contains only odd
Fourier modes.

To determine $\lambda_m$, we apply the angular
Poisson operator

\begin{equation}
\mathcal{L}_\beta
=
\frac{d^2}{d\phi^2}+\beta^2
\end{equation}

to a weighted basis function
$s^{\lambda_m}g_j(\phi)$. \rev{Here $g_j(\phi)=\cos(2j\phi)$ for even multipoles and $g_j(\phi)=\cos\phi\cos(2j\phi)$ for odd multipoles.} This gives

\begin{equation}
\begin{aligned}
\mathcal{L}_\beta[s^{\lambda_m}g_j]
=
s^{\lambda_m-2}
\Big[
&s^2g_j''
+2\lambda_m ss'g_j'
\\
&+
\big(
\lambda_m(\lambda_m-1)(s')^2
+\lambda_m ss''
+\beta^2s^2
\big)g_j
\Big].
\end{aligned}
\label{eq:weighted_fourier_operator_general}
\end{equation}

Here,

\begin{equation}
s'=2\epsilon\sin2\phi,
\qquad
s''=4\epsilon\cos2\phi.
\end{equation}

Choosing

\begin{equation}
\lambda_m-2=\nu_m
\end{equation}

gives

\begin{equation}
\lambda_m=\nu_m+2
=\frac{\beta-m+2}{2}.
\label{eq:weighted_lambda}
\end{equation}

With this choice, applying the angular Poisson
operator produces the same factor $s^{\nu_m}$
that appears in the prescribed convergence.
This factor can then be removed from both sides,
leaving an equation for the remaining angular
structure.

\subsection{Even and odd multipoles}

For even multipole orders, only even circular
Fourier harmonics are required. The weighted
potential is therefore represented by

\begin{equation}
F_m^{(N)}(\phi)
=
s(\phi)^{\lambda_m}
\sum_{j=0}^{N-1}
c_j^{(m)}\cos(2j\phi),
\qquad m\ \mathrm{even}.
\label{eq:weighted_fourier_even}
\end{equation}

In particular, for $m=4$ the exponent becomes

\begin{equation}
\lambda_4=\frac{\beta-2}{2}.
\end{equation}

For odd multipoles, the angular convergence
contains an additional factor $\cos\phi$.
We therefore use

\begin{equation}
F_m^{(N)}(\phi)
=
\cos\phi\,s(\phi)^{\lambda_m}
\sum_{j=0}^{N-1}
c_j^{(m)}\cos(2j\phi),
\qquad m\ \mathrm{odd}.
\label{eq:weighted_fourier_odd}
\end{equation}

For the multipoles considered in this work,

\begin{equation}
\lambda_1=\frac{\beta+1}{2},
\qquad
\lambda_3=\frac{\beta-1}{2}.
\end{equation}

Since

\begin{equation}
\cos\phi\cos(2j\phi)
=
\frac{
\cos[(2j+1)\phi]+\cos[(2j-1)\phi]
}{2},
\end{equation}

the weighted basis preserves the odd parity of
the $m=1$ and $m=3$ perturbations.

\subsection{Determination of the weighted Fourier coefficients}

Unlike the ordinary Fourier representation, the
weighted coefficients cannot be determined
independently. Differentiation of the elliptical
weight couples the individual circular Fourier
modes.

We insert the truncated weighted ansatz into the
angular Poisson equation and remove the common
factor $s^{\nu_m}$. This gives

\begin{equation}
\sum_{j=0}^{N-1}c_j^{(m)}R_j(\phi)
=
B_m(\phi),
\end{equation}

where $R_j(\phi)$ is the transformed angular
Poisson operator applied to the $j$th weighted
basis function. \rev{From Eq.~\eqref{eq:weighted_fourier_operator_general} it is explicitly}
\begin{equation}
\rev{R_j(\phi)=s(\phi)^{-\nu_m}\mathcal{L}_\beta[s(\phi)^{\lambda_m}g_j(\phi)].}
\end{equation}
The remaining source term is

\begin{equation}
B_m(\phi)=
\begin{cases}
K_mP_{m/2}(\cos2\phi),
& m\ \mathrm{even},
\\[0.8em]
K_m\cos\phi\,P_{(m-1)/2}(\cos2\phi),
& m\ \mathrm{odd}.
\end{cases}
\end{equation}

Projecting onto the corresponding circular
Fourier harmonics gives the linear system

\begin{equation}
\mathbf{M}\mathbf{c}=\mathbf{b},
\label{eq:weighted_fourier_linear_system}
\end{equation}

with

\begin{equation}
M_{ij}
=
w_i\int_0^{2\pi}
R_j(\phi)h_i(\phi)\,d\phi,
\qquad
b_i
=
w_i\int_0^{2\pi}
B_m(\phi)h_i(\phi)\,d\phi.
\end{equation}

Here, $h_i(\phi)=\cos(2i\phi)$ for even multipoles
and $h_i(\phi)=\cos[(2i+1)\phi]$ for odd multipoles.
The normalization is $w_0=1/(2\pi)$ for the
constant even mode and $w_i=1/\pi$ otherwise.

The resulting matrix is generally not diagonal,
and the coefficients are obtained by solving
Eq.~\eqref{eq:weighted_fourier_linear_system}.
Since the matrix and source vector are determined
by $q$ and $\beta=3-\gamma$, the coefficients
$c_j^{(m)}$ are not additional free lens-model
parameters.

\subsection{Comparison with the ordinary Fourier representation}

Both representations solve the same angular Poisson
equation and describe the same physical multipole.
In the ordinary representation, the Fourier modes
are independent, while in the weighted representation
part of the elliptical angular dependence is already
contained in the basis functions. This can reduce
the number of terms required for an accurate
reconstruction, at the cost of solving a coupled
linear system.

\begin{figure}[htbp]
    \centering
    \includegraphics[width=\linewidth]{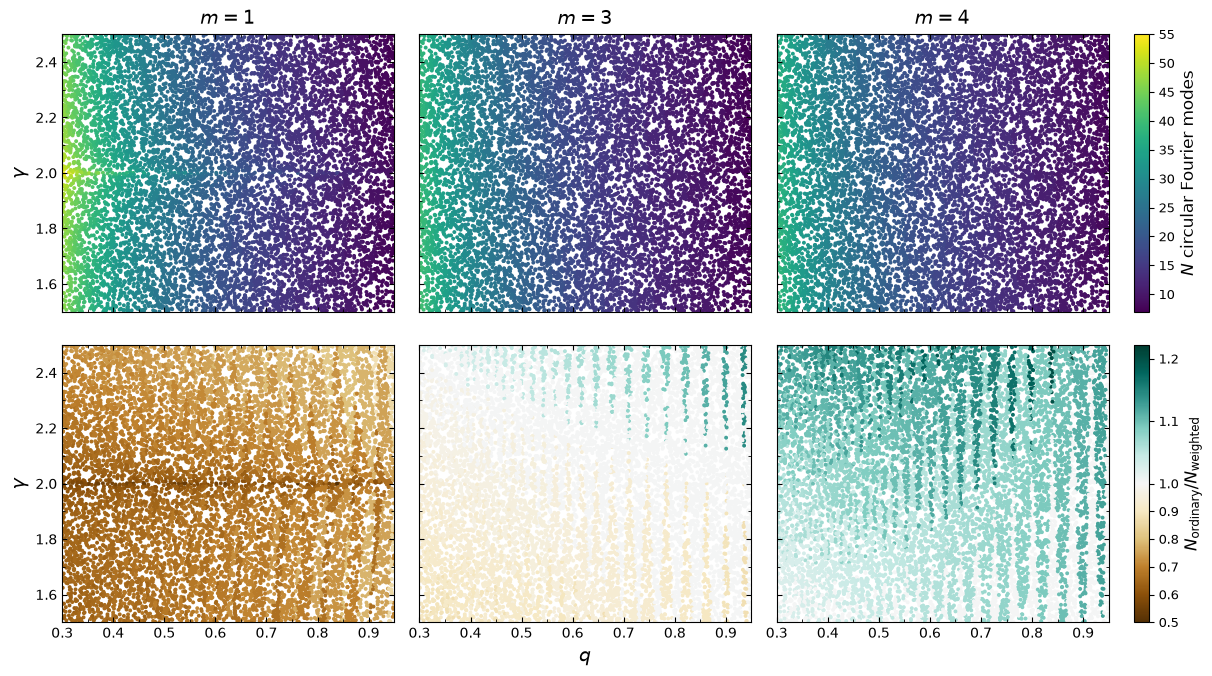}
    \caption{
    Comparison of the Fourier truncation requirements
    for the ordinary and weighted representations.
    The number of terms required by the weighted
    representation and the ratio of \rev{ordinary to weighted} Fourier terms are shown as functions
    of the model parameters. Ratios \rev{above} 1
    indicate that fewer terms are required by the
    weighted representation. The comparison
    illustrates the improved convergence for the
    $m=3$ and $m=4$ perturbations and the numerical
    difficulties encountered for $m=1$ near
    $\gamma=2$.
    }
    \label{fig:weighted_truncation_comparison}
\end{figure}

Figure~\ref{fig:weighted_truncation_comparison}
compares the required number of weighted Fourier
terms with the ordinary representation. For the
$m=3$ and $m=4$ perturbations, the weighted
representation generally requires fewer terms,
since part of the elliptical angular structure is
already incorporated into the weight.

For $m=1$, however, the ordinary representation
requires fewer terms over the sampled parameter
range. A further difficulty arises near
$\gamma=2$, where the $n=1$ circular Fourier
harmonic becomes resonant. In the ordinary
representation, this contribution can be isolated
and regularized analytically through the logarithmic
radial potential. In the weighted representation,
the elliptical weight couples the Fourier modes,
making the resonant contribution more difficult
to isolate. Regardless of axis ratio $q$, for $m=1$ the linear system require systematically more terms for $\gamma \sim 2$ as seen in
Fig.~\ref{fig:weighted_truncation_comparison}.

Finally, in the circular limit $q\rightarrow1$,
the ellipticity parameter approaches zero and
$s(\phi)\rightarrow1$. The weighted basis therefore
reduces to the ordinary circular Fourier basis.

The weighted representation provides an alternative
parametrization that can improve numerical
convergence for higher multipole orders. However,
the coupled coefficients and the difficulties near
resonance make the ordinary Fourier representation
more practical for the applications considered
in this work.



\end{document}